\documentclass[conf]{new-aiaa}

\usepackage[utf8]{inputenc}

\usepackage{graphicx}
\usepackage{amsmath}
\usepackage{amsbsy}
\usepackage{amssymb}
\usepackage[version=4]{mhchem}
\usepackage{siunitx}
\usepackage{longtable,tabularx}
\usepackage{booktabs}
\usepackage{braket}
\usepackage{lettrine}
\usepackage{enumitem}
\usepackage{tikz}
\usepackage{url}
\usepackage{placeins}
\usetikzlibrary{decorations.pathreplacing,positioning,calc,arrows.meta,fit,backgrounds}
\definecolor{qcolor}{HTML}{009E73}
\definecolor{ccolor}{HTML}{E69F00}
\newcommand{\vqcfdS}{\mbox{VQCFD-Spectral}}
\newcommand{\vqcfdP}{\mbox{VQCFD-PQC}}

\title{A Variational Lattice Boltzmann Approach to Quantum Computational Fluid Dynamics: Platform, Error Budget, and Verification}

\author{Madhava Syamlal, Carter Copen, and Prakash Saini}
\affil{QubitSolve Inc., Morgantown, WV, 26505, USA}
\author{Sankaran Sundaresan}
\affil{QubitSolve Inc., Morgantown, WV, 26505, USA, and\\ Department of Chemical and Biological Engineering, Princeton University, Princeton, NJ, 08544, USA}
\author{Benjamin P. Hall}
\affil{Infleqtion Inc., Chicago, IL, 60604, USA}

\begin{document}

\maketitle

\begin{abstract}
High-fidelity Computational Fluid Dynamics (CFD) on classical computers is limited by memory and data movement. Quantum computers offer a different trade: a flow field on $N$ grid points can be held in $\log_2 N$ qubits. Whether this compact representation can yield a faster solver is an open question. This paper reports the status of one approach, Variational Quantum Computational Fluid Dynamics (VQCFD), which casts the Lattice Boltzmann Method (LBM) as a hybrid quantum--classical computation. We describe QubitFlux, a platform that hosts VQCFD solvers and runs an OpenFOAM-compatible case on classical, simulated-quantum, and quantum-hardware backends. The solver studied here holds each distribution function as $M$ cosine modes and needs no optimizer. We also introduce a nine-level error budget that lets the errors of a quantum CFD solution be switched on one at a time, and apply it to plane Couette flow on a $4\times4$ lattice on simulated-quantum backends. For this case, the reformulation reproduces classical LBM to machine precision, and with an exact state preparation the representation error is at round-off. In contrast, the sampling error from a finite number of repetitions (shots) per circuit accumulates along the trajectory: at $10^{5}$ shots per circuit, the velocity error after 100 steps is about 10\%. Simulated device noise adds a bias that takes the solution past a pre-specified acceptance threshold within five steps. For this case the solver also has a cheap classical counterpart, so the case is a testbed, not a route to advantage. Quantum advantage is realizable only if both errors are under control, the mode count grows slowly enough with $N$, the quantities of interest stay few as $N$ grows, and the representation has no classical counterpart of similar cost. We claim none here. The results establish a verified baseline, a platform, and a method for measuring progress toward advantage.
\end{abstract}

\section{Nomenclature}

{\renewcommand\arraystretch{1.0}
\noindent\begin{longtable*}{@{}l @{\quad=\quad} l@{}}
$\boldsymbol{a}$ & coefficient vector delivered by the circuits in a time step, $M$ coefficients per lattice velocity \\
$\boldsymbol{c}_v$ & normalized coefficient vector of direction $v$ \\
$\mathcal{C}$, $\mathcal{C}_{\mathrm{true}}$ & cost function minimized by \vqcfdP{}, and its value at the reference solution \\
$\mathbf{C}_v$, $C_{\ell v}$ & velocity of lattice direction $v$, and its $\ell$th component ($\ell$ = 1, 2, 3 for $x$, $y$, $z$) \\
$c_s$        & speed of sound \\
$D_c$        & circuit depth after compilation \\
$e_a$, $e_b$, $e_c$ & per-step relative errors of reformulation, representation, and optimization (\vqcfdP{} only) \\
$e_T$        & cumulative relative error at the final time \\
$e_s$, $e_n$, $e_q$ & coefficient-vector errors: shot-based simulator, noisy simulator, quantum processor \\
$e_s^{u}$, $e_n^{u}$, $e_q^{u}$ & velocity-profile errors on the same three backends \\
$\mathcal{F}$, $\mathcal{F}^{Q}$ & lattice Boltzmann update operator and its VQCFD reformulation \\
$f_v$        & $v^{\mathrm{th}}$ particle velocity distribution  \\
$\bar f_v$        & particle velocity distribution scaled to unit norm, $f_v/\Lambda_v$  \\
$f_v^{eq}$   & equilibrium velocity distribution  \\
$f_v^{(M)}$  & distribution reconstructed from the $M$ retained modes \\
$G_1$, $G_2$, $G_m$ & single-qubit gate, two-qubit gate, and measurement counts of a compiled circuit \\
$L$          & characteristic length of the problem\\
$m_j$        & mask that selects the bulk or the wall lattice points \\
$M$          & number of retained cosine modes \\
$M_x$, $M_y$, $M_z$ & number of retained modes in each direction \\
$\mathrm{Ma}$& Mach number = $U/c_s$ \\
$N$          & number of lattice points \\
$N_d$        & number of lattice points across the channel \\
$N_t$        & number of time steps \\
$N_v$        & number of particle velocity distributions \\
$N_w$        & number of wall reflections of the lattice velocities \\
$n$          & number of qubits per particle velocity distribution, $\log_2 N$ \\
$n_s$        & number of shots (repeated executions) per circuit \\
$\langle O\rangle$ & expectation value of an observable \\
$P_{\mathrm{succ}}$ & clean fraction, the probability that a shot executes with no fault \\
$P_{\mathrm{post}}$ & post-selection success probability \\
$p$          & probability of the measured outcome of a circuit, $w^{2}$ \\
$Q_{5E7}$    & ratio of VQCFD to classical time to solution at $5\times10^{7}$ grid points \\
$q_M$        & readout overhead for extracting a quantity of interest \\
$\mathrm{Re}$ & Reynolds number = $UL/\nu$ \\
$T_1$, $T_2$ & qubit relaxation and dephasing times \\
$T_{\min}$   & effective coherence time, $(1/T_1 + 1/T_2)^{-1}$ \\
$T_k$        & cosine mode $k$ \\
$t$          & time \\
$t_f$        & final time \\
$U$          & characteristic velocity of the problem\\
$U(\boldsymbol{\theta})$ & unitary transformation implemented by a parameterized quantum circuit \\
$u_j$        & velocity component \\
$\boldsymbol{u}$ & velocity field decoded from the coefficient vector \\
$v$          & index of the lattice velocity \\
$w$          & overlap amplitude measured by a circuit \\
$\mathbf{x}_j$ & position of lattice point $j$ \\
$Z$          & number of successful outcomes among $n_s$ shots \\
$\Delta t$   & time step \\
$\Delta x$   & lattice spacing \\
$\delta_{\mathrm{total}}$ & global failure budget shared by the interval estimates of a time step \\
$\varepsilon$ & tolerance to which observables are extracted \\
$\varepsilon_1$, $\varepsilon_2$, $\varepsilon_m$ & single-qubit gate, two-qubit gate, and readout error rates \\
$\eta$       & Kolmogorov length scale \\
$\Lambda_v$  & norm of $f_v$, so that $f_v = \Lambda_v \bar f_v$ \\
$\lambda$    & coherence time in units of the gate duration, $T_{\min}/\tau_g$ \\
$\nu$        & kinematic viscosity \\
$\rho$       & density \\
$\rho_0$     & reference density \\
$\boldsymbol{\theta}_v$ & parameters of the parameterized quantum circuit of direction $v$ (\vqcfdP{}) \\
$\tau$       & BGK collision time scale \\
$\tau_g$     & gate duration \\
$\chi$       & bond dimension of a matrix product state \\
\multicolumn{2}{@{}l}{\emph{Subscript}}\\
sv           & exact state-vector result, the reference for levels 7 to 9 \\
\end{longtable*}}
\addtocounter{table}{-1}

\section{Introduction}
\label{sec:intro}

\enlargethispage{6pt}
\lettrine{T}{he} central task of Computational Fluid Dynamics (CFD) is to compute solutions of the Navier--Stokes equations efficiently. The equations have been known for nearly two centuries, but at the Reynolds numbers of practical interest their solutions couple a vast range of scales, and this multiscale coupling is the ``turbulence problem.'' For the engineer, the problem is a pragmatic one: predicting mean quantities such as lift, drag, and heat flux, and sometimes the large-scale unsteady fluctuations, with acceptable accuracy and cost~\cite{sreenivasan_what_2025}. The range of scales is set by the ratio of the integral scale $L$, the size of the energy-containing motion, to the Kolmogorov length $\eta$, the smallest dynamically active scale. In the statistically steady state~\cite{sreenivasan_what_2025}
\begin{equation}
  \frac{L}{\eta} \sim \mathrm{Re}^{3/4}.
  \label{eq:length_scaling}
\end{equation}
A Direct Numerical Simulation (DNS) that resolves all scales therefore needs about $(L/\eta)^{3} \sim \mathrm{Re}^{9/4}$ grid points. Because a stable time step shrinks with the grid spacing, it also needs about $\mathrm{Re}^{3/4}$ time steps for each large-eddy turnover, so the total work grows as $\mathrm{Re}^{3}$. The largest simulations to date, on $32{,}768^{3}$ grids, reach Reynolds numbers only a few percent of those of many engineering flows~\cite{sreenivasan_what_2025}. Hence engineering practice relies on Reynolds-Averaged Navier--Stokes (RANS) and Large Eddy Simulation (LES) models, whose approximations are not adequately controlled.

Many industrial flows that demand high predictive accuracy are dominated by turbulent separation, where these models are least reliable. An example is an aircraft in the high-lift configurations of takeoff and landing. There is growing evidence that such flows will require scale-resolving methods such as wall-modeled LES~\cite{slotnick_grand_2021}. The NASA CFD Vision 2030 study likewise found that the inability to predict separated flows confines reliable CFD to a small region of the design space. It set LES of a powered aircraft across the full flight envelope as its first Grand Challenge~\cite{slotnick_cfd_2014}. The payoff would be large: sufficiently resolved CFD could reduce aircraft certification costs by hundreds of millions of dollars~\cite{nielsen_impact_2022}. Conventional high-performance computing alone is unlikely to deliver it. The Vision 2030 study judged wall-modeled LES of a high-aspect-ratio wing at flight Reynolds numbers to be out of reach even for the 30-exaFLOP/s machine projected for 2030~\cite{slotnick_cfd_2014}.

This gap comes from how computers are built. CFD performance is governed more by sustained memory bandwidth than by peak floating-point rate; moving data consumes power, so future systems will have less memory per processing element; and the end of feature-size shrinking is in sight~\cite{slotnick_cfd_2014}. Consistent with this, our roofline analysis of a lattice Boltzmann solver on Frontier found time to solution bounded by memory bandwidth at moderate grid sizes and by inter-node communication at large ones~\cite{syamlal_computational_2024-1}.

Quantum computing offers a different way to represent and manipulate a flow field: $n$ qubits hold $2^n$ amplitudes, so a field with $N$ values can be amplitude-encoded in $\log_2 N$ qubits, and about 80 qubits match the $\mathrm{Re}^3$ complexity of full-scale aircraft design~\cite{succi_quantum_2023}. Turning this compression into a speedup is far from straightforward, however. Quantum operations are linear and unitary, and quantum states cannot be copied, which makes nonlinear and dissipative terms difficult to evaluate~\cite{succi_quantum_2023, bharadwaj_simulating_2024}. Loading data into, and reading a full solution out of, a quantum state generally cost $\mathcal{O}(N)$ operations, so the data crossing the quantum--classical boundary must be kept small~\cite{bharadwaj_simulating_2024, givi_quantum_2020}. As a result, any advantage is expected to be highly problem dependent. The most plausible targets are DNS-like and high-fidelity LES calculations, not mature RANS pipelines~\cite{cecile_quantum_2026}.

We reported the verification and performance estimation of a variational form of the Lattice Boltzmann Method (LBM) in Ref.~\cite{syamlal_computational_2024-1}. In this method, Variational Quantum Computational Fluid Dynamics (VQCFD), each LBM time step becomes an optimization problem. In the solver of that study, which we now call \vqcfdP{}, Parameterized Quantum Circuits (PQCs) represent the flow field, and a classical optimizer adjusts their parameters. The LBM suits this approach because its collisions are local and its streaming follows fixed lattice directions. A first estimate in that study found the prototype far slower than classical LBM on Frontier at $5\times10^{7}$ grid points. The study also identified ways to speed it up, which are being implemented in QubitFlux, a CFD-to-quantum-to-CFD platform designed to let CFD engineers without quantum expertise run quantum CFD experiments and develop useful applications.

The present study uses a second VQCFD solver, \vqcfdS{}. It represents the flow field by a truncated set of cosine modes and computes the new mode coefficients at each time step directly from the circuit outputs. Hence it needs no optimizer iterations. The cost of a time step is fixed by the circuits evaluated, and the training difficulties of variational circuits, such as vanishing gradients, do not arise. All results in this paper were obtained with \vqcfdS{}; \vqcfdP{} is not run here. Both solvers are part of QubitFlux and share the VQCFD treatment of the nonlinear collision term.

Section~\ref{sec:approaches} reviews quantum CFD approaches. The paper then makes three contributions. First, Sec.~\ref{sec:method} describes \vqcfdS{} and how it divides a time step between a quantum and a classical computer. Second, Sec.~\ref{sec:platform} describes QubitFlux, the platform that implements it. Third, Sec.~\ref{sec:errors} introduces a nine-level error budget for a quantum CFD solution, and Secs.~\ref{sec:results} and \ref{sec:discussion} apply it to plane Couette flow on exact, shot-based, and noisy simulators, with early observations from quantum hardware, and state what the results show. Section~\ref{sec:advantage} then offers a perspective on quantum advantage. It is an inference from our results and the published cost analyses, not a result of this study. Section~\ref{sec:status} sets out the work ahead, and Sec.~\ref{sec:conclusion} concludes.

\section{Quantum CFD Approaches}
\label{sec:approaches}
Recent reviews~\cite{givi_quantum_2020, succi_quantum_2023, bharadwaj_simulating_2024, cecile_quantum_2026} group quantum CFD algorithms into two kinds. Fully quantum methods encode the discretized fields and operators on the Quantum Processing Unit (QPU) and generally require fault-tolerant hardware. Hybrid quantum--classical methods pair shallow PQCs with classical processing, usually an optimizer. Both share the same representation advantage: a field with $N$ degrees of freedom is stored in $\mathcal{O}(\log N)$ qubits. That compression yields an end-to-end advantage, however, only if state preparation, operator implementation, and observable extraction are also efficient~\cite{cecile_quantum_2026}.

\textbf{Quantum linear solvers}, such as the Harrow--Hassidim--Lloyd (HHL) algorithm and the Variational Quantum Linear Solver (VQLS)~\cite{meena_solving_2024, song_incompressible_2025, williams_quantum_2024, inger_hhl-based_2026}, target the linear systems that arise from discretized Navier--Stokes or pressure-Poisson equations. For sparse, well-conditioned matrices, the computing cost of HHL-type solvers grows only polylogarithmically with the number of unknowns $N$~\cite{givi_quantum_2020}. Their output is a quantum state proportional to the solution, suitable for computing expectation values rather than the full field~\cite{givi_quantum_2020, cecile_quantum_2026}. Their practical utility is constrained by a condition number that worsens with mesh refinement~\cite{meena_solving_2024, cecile_quantum_2026}, by $\mathcal{O}(N)$ state-preparation and tomographic-readout costs at every iteration~\cite{inger_hhl-based_2026, song_incompressible_2025, cecile_quantum_2026}, and by information-theoretic limits on classical--quantum data exchange~\cite{zhuang_pathway_2025}: $n$ qubits yield at most $n$ bits of classical information when measured (the Holevo bound), and an unknown quantum state cannot be copied (the no-cloning theorem).

\textbf{Carleman linearization}~\cite{itani_quantum_2024, li_potential_2025, zamora_quantum_2026} embeds a nonlinear system, such as the LBM collision operator, into a higher-dimensional linear system that a quantum linear solver can treat. Liu et al.\ introduced it into quantum algorithms for dissipative quadratic differential equations~\cite{liu_efficient_2021_fixed} and proved convergence when $R < 1$, where $R$ measures the ratio of nonlinearity and forcing to linear dissipation. They also proved a lower bound showing that strongly nonlinear dynamics are intractable for $R \ge \sqrt{2}$. In lattice Boltzmann form, the nonlinearity is measured by the Mach number rather than the Reynolds number, and the Mach number is typically well below 1, so the nonlinearity stays weak~\cite{succi_quantum_2023}. Even so, the truncation for the LBM converges only below a Reynolds-number threshold, the fluid-dynamical form of the condition $R < 1$~\cite{jennings_end--end_2025}. The embedding also generates a hierarchy of variables whose dimensionality and nonlocality grow with the truncation order~\cite{succi_quantum_2023}. An end-to-end analysis has identified four severe bottlenecks~\cite{jennings_end--end_2025}. Three belong to the embedding itself: the truncation may not converge, time steps must be prohibitively small, and the condition number scales unfavorably. The fourth, inefficient data extraction, affects every quantum method.

\textbf{Hamiltonian simulation and reformulation approaches} recast the flow equations in the form a quantum computer evolves directly: a unitary, Schr\"odinger-like evolution. Hamiltonian simulation carries out such an evolution without matrix inversion, at a cost that grows linearly with the simulated time, but it applies directly only to linear dynamics without dissipation~\cite{cecile_quantum_2026}. Schr\"odingerization maps a linear non-unitary evolution to a unitary one in a larger space~\cite{jin_quantum_2024}. For linear dynamics that satisfy a dissipativity condition, its cost, counted as the number of times the algorithm must access the system's matrix, is the lowest possible~\cite{jin_quantum_2024}. Two reformulations are linear by construction~\cite{succi_ensemble_2023, meng_quantum_2023, bharadwaj_simulating_2024}. The functional Liouville equation requires a closure in a space whose dimension equals the number of grid nodes~\cite{succi_quantum_2023}, and the hydrodynamic Schr\"odinger (inverse Madelung) transform acquires extra terms for dissipation and for non-gradient (namely, rotational) flow~\cite{succi_quantum_2023}. Neither has yet been shown to scale to engineering geometries.

\textbf{Quantum lattice Boltzmann frameworks} evolve the LBM distribution function directly on the QPU. They keep the local collisions and linear streaming of the LBM and need no global Poisson solve~\cite{succi_quantum_2023, cecile_quantum_2026}. Their cost is set by the implementation of the collision operator, the number of time steps, and the extraction of observables~\cite{cecile_quantum_2026}. Most implementations target linear transport and advection--diffusion equations~\cite{schalkers_efficient_2024, kocherla_fully_2024, nagel_quantum_2025, duong_quantum_2026}. Open-source software stacks are now available~\cite{georgescu_qlbm_2025}, and hybrid nonlinear schemes have been demonstrated on hardware~\cite{bastida-zamora_quantum_2026}. To our knowledge, none yet solves the nonlinear Navier--Stokes equations in an end-to-end CFD workflow.

\textbf{Variational quantum algorithms}~\cite{mcclean_theory_2016, lubasch_variational_2020, cerezo_variational_2021, jaksch_variational_2022, over_boundary_2025, bengoechea_towards_2024} represent the solution with a PQC, $\ket{\psi(\boldsymbol\theta)} = U(\boldsymbol\theta)\ket{0}$. A classical optimizer adjusts $\boldsymbol\theta$ to minimize a cost function, such as a PDE residual, an energy, or a time-stepping error. The QPU estimates the terms of this cost as expectation values or overlaps~\cite{cecile_quantum_2026}. In quantum physics-informed neural networks, the circuit acts as a function of the coordinates. In amplitude-encoded solvers, the discretized field itself is stored in the state amplitudes~\cite{cecile_quantum_2026}. The advantages are shallow circuits that suit present Noisy Intermediate-Scale Quantum (NISQ) devices, no global matrix inversion and hence no explicit dependence on the condition number, no long coherent evolution, and direct treatment of nonlinear terms through the cost function~\cite{cecile_quantum_2026}. The limitations are of several kinds. Repeated measurement and re-initialization are costly and add sampling noise~\cite{succi_quantum_2023, bharadwaj_simulating_2024}. The number of optimizer iterations is unpredictable~\cite{cecile_quantum_2026}, and expressive ans\"atze (circuit templates) suffer from barren plateaus, regions where the gradients vanish~\cite{larocca_barren_2025}. The circuits that evaluate the cost are more sensitive to noise than the circuit that prepares the state~\cite{cecile_quantum_2026}. Errors accumulate across time steps, although warm starts and error mitigation help control them~\cite{cecile_quantum_2026}. Our first VQCFD solver, \vqcfdP{}~\cite{syamlal_computational_2024-1}, is an amplitude-encoded variational method of this kind. \vqcfdS{}, described in the next section and used for all results in this paper, keeps the variational cost function but needs no optimizer, so the iteration count and barren plateaus do not arise. Sampling noise and error accumulation remain.

\section{The VQCFD Method}
\label{sec:method}

This section describes how VQCFD advances one lattice Boltzmann time step: what is held on the quantum computer, what is computed there, and what passes to the classical computer. The questions of cost and scaling that this raises are taken up in Sec.~\ref{sec:advantage}. The section refers in places to the backends on which the method was run, which Sec.~\ref{sec:platform} describes. They are exact simulation (circuit emulation and state-vector simulation); shot-based simulation, which samples each circuit a finite number of times; noisy simulation, which adds a model of device errors; and quantum hardware.

\subsection{The Lattice Boltzmann Method as a Quantum-Compatible Foundation}

VQCFD does not discretize the Navier--Stokes equations directly. It is built on the LBM, a well-established CFD method that solves a discretized Boltzmann equation on a lattice. In the low-Mach-number limit ($\mathrm{Ma} \ll 1$), the LBM recovers the Navier--Stokes equations with second-order accuracy~\cite{kruger_lattice_2016}.

Four features of the LBM suit a quantum implementation:

\begin{enumerate}[leftmargin=*]
  \item \textbf{No global solver.} The LBM needs no Poisson solve for the pressure. This removes a major bottleneck of classical CFD and simplifies the quantum formulation.

  \item \textbf{Fixed streaming.} The streaming step shifts data along fixed lattice directions. Such shifts are easier to express as quantum circuits than an upwind advection scheme, whose stencil changes with the sign of the local velocity.

  \item \textbf{Local nonlinearity.} The nonlinear advection term $u_i\,\partial u_j/\partial x_i$ of the Navier--Stokes equations becomes a product $u_i u_j$ in the equilibrium distribution of the collision term, evaluated at each lattice point with no derivatives. A product taken point by point is an inner product of two encoded distribution functions, which a single circuit estimates. The nonlinear term therefore enters the cost function directly, with no linearization (Sec.~\ref{sec:direct_encoding}).

  \item \textbf{Flexible boundaries.} The LBM handles complex and moving boundaries, such as the embedded geometries supported by the platform (Sec.~\ref{sec:platform}).
\end{enumerate}

At each lattice point, a distribution function $f_v$ is defined for each of the $N_v$ lattice velocities, $v = 0, \dots, N_v - 1$. The distributions evolve as
\begin{equation}
\label{eq:lbm}
  f_v(\mathbf{x}_j + \mathbf{C}_{v}\Delta t,\, t + \Delta t)
  = f_v(\mathbf{x}_j, t)
    - \frac{\Delta t}{\tau}\!\left[f_v(\mathbf{x}_j, t)
      - f_v^{\mathrm{eq}}(\mathbf{x}_j, t)\right],
\end{equation}
where $\mathbf{x}_j$ is the position of lattice point $j$, $\mathbf{C}_v$ is the velocity of direction $v$, $\tau$ is the Bhatnagar--Gross--Krook (BGK) relaxation time, and $f_v^{\mathrm{eq}}$ is the equilibrium distribution, which is quadratic in the velocity. The density and momentum are recovered from $f_v$ as
\begin{equation}
\label{eq:rho}
\rho = \sum_v f_v,
\end{equation}
\begin{equation}
\label{eq:rhoU}
\rho u_\ell = \sum_v C_{\ell v} f_v, \qquad \ell = 1,2,3.
\end{equation}

\subsection{Amplitude Encoding}

Amplitude encoding stores a field with $N$ values in the amplitudes of a quantum state of only $n = \log_2 N$ qubits. For the distribution function of direction $v$,
\begin{equation}
  |\bar{f}_v\rangle = \sum_{j=0}^{N-1} \bar{f}_{jv}\,\ket{j},
\end{equation}
where $\ket{j}$ is the basis state of lattice point $j$, and $\bar{f}_{v} = f_v/\Lambda_v$, where $\Lambda_v$ is the norm of $f_v$, and the state $\bar{f}_v$ has unit norm (the squared amplitudes sum to one).

The state is not an array that can be read point by point. A measurement returns a single lattice index $j$, with probability $\bar{f}_{jv}^{2}$, and destroys the state. Reading out the whole field would take at least on the order of $N$ repeated preparations and measurements, which would erase the gain from the compact storage. Global quantities such as lift and drag, often the main outputs in engineering, can instead be estimated from repeated measurements of the state, called shots, to an accuracy set by the number of shots. Each such estimate carries sampling error, one of the error sources measured in Sec.~\ref{sec:results}.

\subsection{The VQCFD-Spectral Solver}
\label{sec:vqa}

\begin{figure}[hbt!]
  \centering
  \begin{tikzpicture}[
      box/.style={draw, rounded corners=3pt, align=center, font=\footnotesize, inner sep=4pt, minimum height=1.35cm},
      qbox/.style={box, fill=qcolor!35, draw=qcolor!90!black, text width=2.7cm},
      cbox/.style={box, fill=ccolor!35, draw=ccolor!90!black, text width=3.6cm},
      bigN/.style={-{Latex[length=2.6mm]}, line width=2.4pt, qcolor!80!black},
      midM/.style={-{Latex[length=2.2mm]}, line width=1.1pt, cyan!60!blue},
      oneO/.style={-{Latex[length=1.8mm]}, line width=0.5pt, black},
      lbl/.style={font=\footnotesize}]
    \node[qbox] (q1) at (0,0) {\textbf{State preparation}\\[1pt] of $\ket{\bar f_v(t)}$\\ from $M$ coefficients};
    \node[qbox] (q2) at (3.8,0) {\textbf{LBM streaming\\ and collision}\\[1pt] terms $\ket{\bar f_p(t)}$};
    \node[qbox] (q3) at (7.6,0) {\textbf{Inner products}\\[1pt] with cosine modes\\ $\braket{T_k|\bar f_p(t)}$};
    \draw[bigN] (q1) -- (q2);
    \draw[bigN] (q2) -- (q3);
    \begin{scope}[on background layer]
      \node[fit=(q1)(q3), fill=qcolor!10, rounded corners=8pt, inner xsep=12pt, inner ysep=14pt, yshift=4pt] (QC) {};
    \end{scope}
    \node[font=\footnotesize\itshape, anchor=north] at (QC.north) {Quantum computer};
    \node[cbox] (c1) at (7.6,-3.55) {\textbf{Closed-form update}\\[1pt] new coefficients from\\ the multi-products;\\ no optimizer loop};
    \begin{scope}[on background layer]
      \coordinate (c1L) at ([xshift=-1.1cm]c1.west);
      \node[fit=(c1)(c1L), fill=ccolor!12, rounded corners=8pt, inner xsep=14pt, inner ysep=15pt, yshift=5pt] (CC) {};
    \end{scope}
    \node[font=\footnotesize\itshape, anchor=north west] at ([xshift=4pt]CC.north west) {Classical computer};
    \node[lbl, anchor=east] (cin) at (-2.4,0) {$\boldsymbol{c}_v(t)$};
    \draw[midM] (cin) -- (q1);
    \draw[midM] (q3) -- node[lbl, left, align=right, pos=0.42] {estimated\\ multi-products} (c1);
    \node[lbl, anchor=east] (lin) at (-2.4,-3.55) {$\Lambda_v(t)$};
    \draw[oneO] (lin) -- (c1);
    \coordinate (out) at (10.75,-3.55);
    \draw[midM] (c1.east) -- (out);
    \node[lbl, anchor=west] at (out) {$\left\{\begin{array}{l}\boldsymbol{c}_v(t+\Delta t)\\[2pt] \Lambda_v(t+\Delta t)\end{array}\right.$};
    \node[draw=black!50, rounded corners=4pt, fill=white, anchor=north west, inner sep=5pt, align=left, font=\footnotesize] (leg) at (-2.9,-4.2) {%
      \textbf{Data size}\\[2pt]
      \tikz{\draw[bigN] (0,0) -- (0.9,0);}\; $\mathcal{O}(N)$, quantum state only\\[2pt]
      \tikz{\draw[midM] (0,0) -- (0.9,0);}\; $\mathcal{O}(M)$ numbers per velocity\\[2pt]
      \tikz{\draw[oneO] (0,0) -- (0.9,0);}\; $\mathcal{O}(1)$};
  \end{tikzpicture}
  \caption{Advancing a single time step with \vqcfdS{}. For each lattice velocity, the quantum computer prepares the distribution function from its $M$ cosine-mode coefficients, applies the LBM streaming and collision terms, and estimates the multi-products of these states with the cosine modes. The classical computer forms the new coefficients from the multi-products in closed form, with no optimizer loop. Arrow thickness and color indicate the relative volume of the data exchanged; the $N$-value field stays on the quantum computer as a quantum state. The figure shows the logarithmic construction, which this paper uses only for the exact verification. The sampled, noisy, and hardware runs use the general loading circuit, for which the classical computer also forms the profile at the $N_d$ points across the channel (Sec.~\ref{sec:vqa}).}
  \label{fig:Algorithm}
\end{figure}
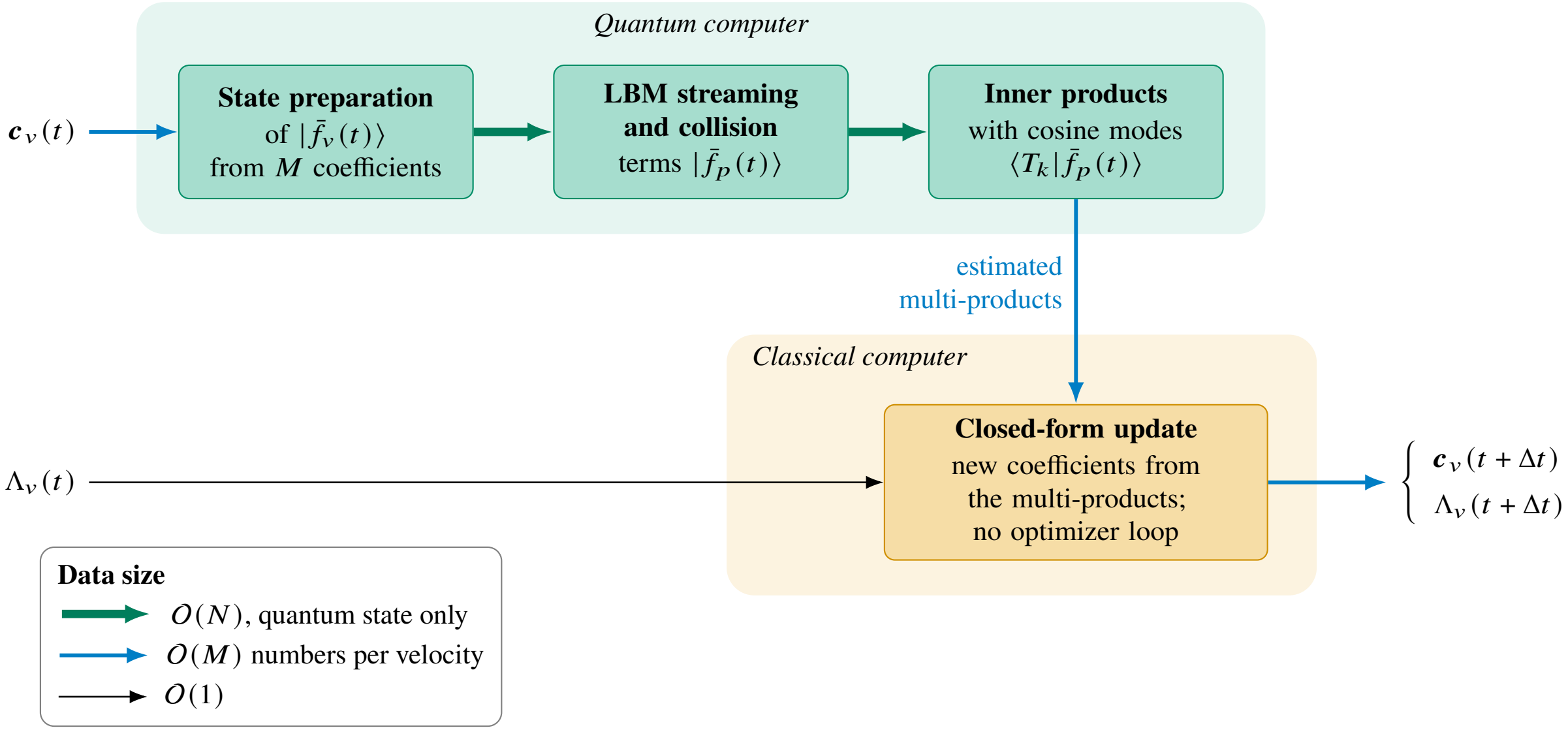

As noted in Sec.~\ref{sec:intro}, quantum states cannot be copied, and their evolution is linear and norm-preserving (unitary). The classical update of Eq.~(\ref{eq:lbm}) does what these constraints forbid: it copies states, applies nonlinear operations, and dissipates. VQCFD therefore splits each time step between a quantum and a classical computer (Fig.~\ref{fig:Algorithm}). Substituting the encoded state into Eq.~(\ref{eq:lbm}) gives a cost function whose minimum is the state at the next time step~\cite{syamlal_computational_2024-1}. The terms of this cost are quantities we call multi-products, defined below. The quantum computer estimates them, and the nonlinear collision term enters them directly (Sec.~\ref{sec:direct_encoding}). In \vqcfdP{}, a Parameterized Quantum Circuit (PQC) represents the state, and a classical optimizer minimizes the cost iteratively~\cite{syamlal_computational_2024-1}.

In \vqcfdS{}, each distribution function is expanded in $M$ orthonormal cosine modes $T_k$, the basis of the type-II discrete cosine transform (DCT-II). In CFD terms, this is a Galerkin projection of the LBM update onto a truncated cosine basis. We explored it to expose, on a case small enough to verify exactly, the issues that any hybrid quantum--classical solver faces: sampling error and its accumulation, device noise, and the data that must cross between the two computers. The $M$ expansion coefficients are the only unknowns of a step. The cost function is quadratic in them, and its optimum, subject to the unit norm of the state, has a closed form, so no optimizer is needed.

A multi-product is the sum over all lattice points of the product of several fields evaluated at the same point. Here the fields are a cosine mode $T_k$, a mask $m$ that selects either the bulk or the wall cells, and one or two encoded distribution functions:
\begin{equation}
\label{eq:multiproducts}
  \sum_{j} T_{kj}\, m_j\, \bar f_{ja}
  \qquad\text{and}\qquad
  \sum_{j} T_{kj}\, m_j\, \bar f_{ja}\, \bar f_{jb}.
\end{equation}
The first kind carries the terms of the lattice Boltzmann update that are linear in the distribution functions; the second carries the quadratic terms of the equilibrium distribution. The largest multi-product therefore has four factors, of which two are encoded distribution functions. Each is estimated by one circuit as the overlap of two prepared states, with the mask and the cosine mode applied as operators between them. In the circuit counts of Sec.~\ref{sec:results}, the multi-products that differ only in the cosine mode are counted together as one family; with $M = 4$, a family is measured by four circuits, one per mode.

The closed form is built from the multi-products. Let $a_{v,k}$ be the projection onto the mode $T_k$ of the right-hand side of Eq.~(\ref{eq:lbm}) for velocity $v$, that is, of the streamed and collided distribution function with its wall terms, evaluated from the states of the previous step. Each $a_{v,k}$ is a weighted sum of the multi-products. The weights contain only $\Delta t/\tau$, the lattice weights, the wall velocity, and the norms $\Lambda$ of the previous step. With $\boldsymbol{a}_v$ the vector of the $M$ values $a_{v,k}$, the new state is $\boldsymbol{c}_v = \boldsymbol{a}_v/\|\boldsymbol{a}_v\|$, with norm $\Lambda_v = \|\boldsymbol{a}_v\|$. The method remains variational in its formulation, since each step minimizes a cost function; in \vqcfdS{} the minimum is found analytically. Each step has three parts. Quantum circuits estimate the multi-products of the cosine modes with the terms of the LBM update, including the collision term. A classical computer combines them into the $M$ new coefficients of each distribution function. A state-preparation circuit then prepares the updated field as a quantum state for the next step. With the logarithmic construction described below, the data exchanged between the two computers do not depend on $N$. The quantum computer sends the estimated multi-products to the classical computer, which returns the $M$ coefficients of each distribution function (36 numbers for the Couette case of Sec.~\ref{sec:results}). The cost of a step is set by the circuits evaluated, not by how fast an optimizer converges, and training difficulties of variational circuits, such as barren plateaus, do not arise.

Because \vqcfdS{} is a Galerkin projection, a classical solver in the same $M$ modes can carry out the same update without sampling noise. Section~\ref{sec:statevector} reports that comparison for the Couette case.

One limit should be stated first: the sampled, noisy, and hardware runs of this paper use a state preparation whose gate count and classical work grow with the lattice, so they do not test how the cost scales with $N$. The platform has two ways to prepare the field as a quantum state. The first computes the cross-channel profile classically by an inverse cosine transform and loads it with a general state-preparation circuit, whose gate count grows with the number of lattice points across the channel, $N_d$; we call this the general loading circuit. The second prepares the state directly from the $M$ coefficients as a linear combination of phase-rotation circuits, a technique that uses auxiliary qubits and keeps only the shots in which they are measured in a prescribed state, with a gate count polynomial in $n = \log_2 N$; we call this the logarithmic construction. The sampled, noisy, and hardware runs of this paper use the general loading circuit. The logarithmic construction is used for the exact verification of Sec.~\ref{sec:statevector}. Both preparations currently handle fields that are a product of a streamwise and a cross-channel profile, which includes the Couette flow of this paper. Fields that vary jointly in both directions are not yet supported on the circuit path. The number of circuits per step is set by the velocity set, the wall boundaries, and $M$, and does not depend on $N$; the circuits themselves grow wider and deeper with the lattice. With the general loading circuit, the classical computer also forms the profile at the $N_d$ points across the channel; the logarithmic construction removes that step.

\subsection{Direct Encoding of the Nonlinear Collision Operator}
\label{sec:direct_encoding}

The nonlinear BGK collision operator enters the cost function directly, with no linearization and no Carleman truncation. The density varies freely and carries the pressure gradient. Only in one term of the collision step, the term of the equilibrium distribution that is quadratic in the velocity, is the density replaced by a reference value $\rho_0$, which keeps that term quadratic in the distribution functions. The algorithm permits $\rho_0$ to be recomputed at every step as an average over all cells or over the fluid cells; in the runs of this paper it is held fixed at $\rho_0 = 1$. The only truncation is that of the cosine basis to $M$ modes, and its effect is measured as the representation error $e_b$ (Sec.~\ref{sec:code_verification}). Carleman methods, by contrast, embed the nonlinearity in a larger linear system truncated at finite order, and that truncation converges only below a Reynolds-number threshold (Sec.~\ref{sec:approaches})~\cite{jennings_end--end_2025}.

Section~\ref{sec:statevector} reports the check of this reformulation against the classical LBM update for the Couette case, in which the density is uniform and equal to $\rho_0$, so that the reference-density approximation is exact.

\section{Software Platform}
\label{sec:platform}

\begin{figure}[hbt!]
  \centering
  \begin{tikzpicture}[
      stage/.style={draw, rounded corners=3pt, minimum height=1.55cm, text width=3.1cm, align=center, font=\small, inner sep=5pt},
      cstage/.style={stage, fill=ccolor!18, draw=ccolor!90!black},
      ctarget/.style={draw, rounded corners=2pt, minimum height=0.95cm, text width=2.55cm, align=center, font=\footnotesize, fill=ccolor!18, draw=ccolor!90!black},
      qtarget/.style={ctarget, fill=qcolor!18, draw=qcolor!90!black},
      num/.style={circle, fill=black!75, text=white, font=\scriptsize\bfseries, inner sep=1.5pt, minimum size=0.38cm},
      arr/.style={-{Latex[length=2mm]}, thick, black!70}]
    \node[cstage] (s1) at (0,0) {\textbf{Flow problem}\\[2pt] set up in OpenFOAM-compatible case formats};
    \node[cstage] (s2) at (4.1,0) {\textbf{QubitFlux translates}\\[2pt] lattice Boltzmann physics turned into quantum circuits};
    \node[stage, fill=white, draw=black!60] (s3) at (8.2,0) {\textbf{Execution}\\[2pt] on a classical solver, on quantum simulators, or on quantum hardware};
    \node[cstage] (s4) at (12.3,0) {\textbf{Results}\\[2pt] flow fields, verification metrics, and diagnostics in standard formats};
    \foreach \n/\i in {s1/1,s2/2,s3/3,s4/4} \node[num] at ([xshift=-2pt,yshift=2pt]\n.north west) {\i};
    \draw[arr] (s1) -- (s2); \draw[arr] (s2) -- (s3); \draw[arr] (s3) -- (s4);
    \node[ctarget] (t1) at (2.0,-2.4) {Laptop or desktop\\multicore CPU};
    \node[ctarget] (t2) at (5.0,-2.4) {GPU workstation};
    \node[ctarget] (t3) at (8.0,-2.4) {HPC cluster\\on AWS};
    \node[qtarget] (t4) at (11.0,-2.4) {Quantum hardware\\IBM, IonQ, Rigetti, IQM};
    \foreach \t in {t1,t2,t3,t4} \draw[arr] (s3.south) -- (\t.north);
    \node[font=\small\itshape, anchor=north] at (6.5,-3.05) {one case file, unchanged; switching target is a setting};
    \node[draw, rounded corners=2pt, fill=ccolor!18, draw=ccolor!90!black, minimum width=0.5cm, minimum height=0.3cm, inner sep=0pt] (lc) at (10.2,-3.75) {};
    \node[font=\footnotesize, anchor=west] at (lc.east) {classical};
    \node[draw, rounded corners=2pt, fill=qcolor!18, draw=qcolor!90!black, minimum width=0.5cm, minimum height=0.3cm, inner sep=0pt] (lq) at (12.3,-3.75) {};
    \node[font=\footnotesize, anchor=west] at (lq.east) {quantum};
  \end{tikzpicture}
  \caption{The QubitFlux pipeline: an OpenFOAM-compatible case is translated into lattice Boltzmann circuits, run on a classical solver, a quantum simulator, or quantum hardware, and returned as flow fields, verification metrics, and circuit diagnostics.}
  \label{fig:platform}
\end{figure}
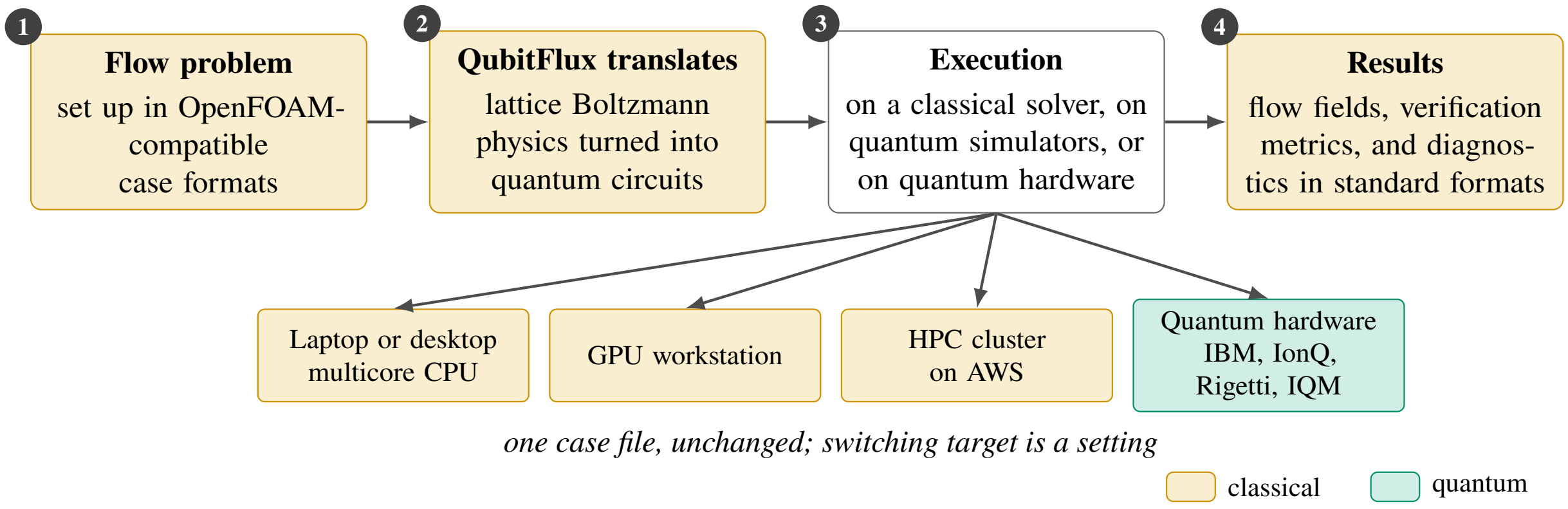

QubitFlux\texttrademark\ is the software platform in which VQCFD is implemented (Fig.~\ref{fig:platform}). It takes a CFD case through its whole life cycle: it reads the mesh and inputs, compiles them into quantum circuits, sends the circuits to a solver and a backend, and post-processes the results. It hides circuit design and the mechanics of quantum hardware from the CFD analyst, much as a cloud service hides server management from its users. The platform hosts two solvers, \vqcfdP{} and \vqcfdS{}, and the design allows others to be added. The design objective is that CFD engineers can run and tailor a solver without quantum expertise, and that new collision models and discretizations arrive as new circuit constructions rather than as new software. The platform and the solver are being developed under a National Science Foundation (NSF) Small Business Innovation Research (SBIR) Phase II project (Award No.~2450661, September 2025--August 2027). Section~\ref{sec:status} summarizes the work done in the project.

A case passes through four stages. First, the flow problem is set up in OpenFOAM-compatible case formats. Platform-specific settings, such as the lattice model and the circuit configuration, go in a \emph{controlQubitfluxDict} file and are preprocessed classically into the data the solver modules use. Second, the lattice Boltzmann physics is translated into quantum circuits. Third, the case runs on one of four backends: circuit emulation, state-vector simulation, shot-based and noisy simulation, or a QPU. Circuit emulation simulates the algorithm classically without building circuits, and it works at lattice sizes beyond the reach of state-vector simulation. State-vector simulation builds the circuits and evaluates them exactly, while shot-based and noisy simulation sample them, without or with a device noise model; all three are for small $N$ only. Fourth, results return in standard formats: flow fields for tools such as ParaView, the verification metrics of Sec.~\ref{sec:code_verification}, and circuit diagnostics for each case. The diagnostics include estimates of how well the circuits fit a given device and how much QPU time they need. Running the same case on these backends in turn is what lets the error budget of Sec.~\ref{sec:errors} switch error sources on one at a time. The platform is built on Qiskit, with BackendV2 adapters for IBM, IonQ, Rigetti, and IQM hardware. New backends plug in beneath the same solver. The results of this paper use only the D2Q9 lattice in a rectangular channel; embedded geometries, three-dimensional lattices, and the IonQ adapter are not exercised here.

The solver layer contains a classical LBM solver and the VQCFD solver, which use the same lattice models, BGK collision, and boundary treatment. The two-dimensional, nine-velocity (D2Q9) lattice is implemented in two dimensions. Components for the three-dimensional, 19-velocity (D3Q19) and three-dimensional, 27-velocity (D3Q27) lattices are implemented, and their end-to-end integration is under way. Supported physics includes periodic boundaries, moving walls, inlet and outlet boundaries, and halfway bounce-back on Cartesian grids with embedded Standard Triangle (or Tessellation) Language (STL) geometries. In this paper, \vqcfdS{} is verified for plane Couette flow (Sec.~\ref{sec:results}). The platform also holds the parameterized circuits and optimizers of \vqcfdP{}. The I/O, verification, diagnostics, and backend layers do not depend on the collision model. Moving to another collision model or discretization then means building new circuits on the existing platform.

One case file, unchanged, runs on a multicore laptop, a GPU workstation, an HPC cluster in the user's own AWS account, or quantum hardware; a setting selects the target. Work is parallelized across the lattice directions and then across the circuits within each. On one 192-core AMD EPYC node (AWS hpc7a.96xlarge, EPYC 9R14), a time step of the quantum solver in exact state-vector simulation of the $4\times4$ Couette case with $M = 4$ went from 183.9~s on one core, the baseline at the start of the parallelization work, to 0.224~s on 192 MPI ranks. That 820-fold reduction is, to rounding, the product of two gains measured separately on the same node and case: 7.9-fold from algorithmic changes (circuits built once and reused, and the many small coordination messages per step collapsed into one), which brought the step to 23.2~s on one core, and 103-fold from parallelism. These times were measured with a separate scaling test case and on a different instance from the runs of Sec.~\ref{sec:statevector}, so they are not comparable with the times reported there. For batched state-vector simulation of 26-qubit circuits, an RTX PRO 6000 GPU with NVIDIA cuStateVec is 42 times faster than its 8-vCPU host (an AWS g7e.2xlarge instance), and 31 times faster at 24 qubits and 5.6 times at 20. These are medians of three runs in double precision, with batches of 4, 8, and 16 circuits at 26, 24, and 20 qubits. Both figures are for classical simulation of circuits; neither is QPU time. They shorten development and resource-estimation runs, not the time a QPU needs to produce a solution.

Hardware runs are cost-controlled: circuits are batched, and calibration is reused. The QPU cost is computed from the actual shot count and checked against the user's spending cap before a job is submitted.

\section{Error Budget and Verification Metrics}
\label{sec:errors}

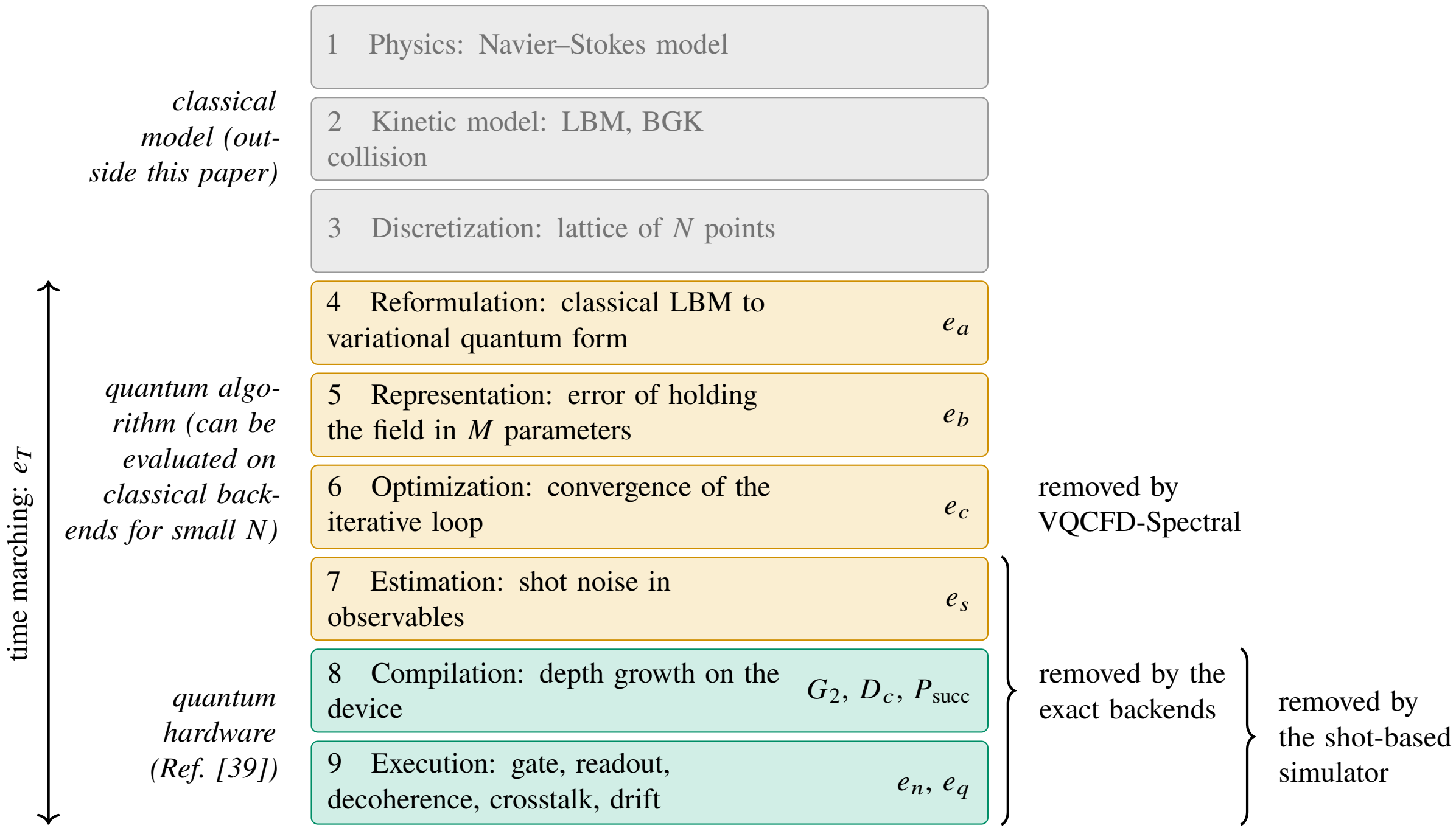
\begin{figure}[hbt!]
  \centering
  \begin{tikzpicture}[
      lvl/.style={draw, rounded corners=2pt, minimum height=0.9cm, text width=7.0cm, align=left, font=\small, inner xsep=5pt},
      outl/.style={lvl, fill=black!8, draw=black!40, text=black!55},
      alg/.style={lvl, fill=ccolor!18, draw=ccolor!90!black},
      hw/.style={lvl, fill=qcolor!18, draw=qcolor!90!black},
      tier/.style={font=\small\itshape, anchor=east, text width=2.3cm, align=right},
      ann/.style={font=\small, anchor=west, text width=2.1cm, align=left}]
    \newcommand{\lv}[2]{\parbox[c]{5.0cm}{\raggedright #1}\hfill #2}
    \node[outl] (l1) at (0,0)     {\lv{1\quad Physics: Navier--Stokes model}{}};
    \node[outl] (l2) at (0,-1.0)  {\lv{2\quad Kinetic model: LBM, BGK collision}{}};
    \node[outl] (l3) at (0,-2.0)  {\lv{3\quad Discretization: lattice of $N$ points}{}};
    \node[alg]  (l4) at (0,-3.0)  {\lv{4\quad Reformulation: classical LBM to variational quantum form}{$e_a$}};
    \node[alg]  (l5) at (0,-4.0)  {\lv{5\quad Representation: error of holding the field in $M$ parameters}{$e_b$}};
    \node[alg]  (l6) at (0,-5.0)  {\lv{6\quad Optimization: convergence of the iterative loop}{$e_c$}};
    \node[alg]  (l7) at (0,-6.0)  {\lv{7\quad Estimation: shot noise in observables}{$e_s$}};
    \node[hw]   (l8) at (0,-7.0)  {\lv{8\quad Compilation: depth growth on the device}{$G_2$, $D_c$, $P_{\mathrm{succ}}$}};
    \node[hw]   (l9) at (0,-8.0)  {\lv{9\quad Execution: gate, readout, decoherence, crosstalk, drift}{$e_n$, $e_q$}};
    \node[tier] at ([xshift=-0.25cm]l2.west) {classical model (outside this paper)};
    \node[tier] at ([xshift=-0.25cm]$(l5.west)!0.5!(l6.west)$) {quantum algorithm (can be evaluated on classical backends for small $N$)};
    \node[tier] at ([xshift=-0.25cm]$(l8.west)!0.5!(l9.west)$) {quantum hardware\\(Ref.~\cite{carter_copen_benchmarking_2027})};
    \draw[thick, <->] ([xshift=-2.85cm]l4.north west) -- ([xshift=-2.85cm]l9.south west) node[midway, font=\small, rotate=90, anchor=south, yshift=1pt] {time marching: $e_T$};
    \node[ann, text width=2.4cm] at ([xshift=12pt]l6.east) {removed by VQCFD-Spectral};
    \draw[decorate, decoration={brace, amplitude=4pt}, thick] ([xshift=4pt]l7.north east) -- ([xshift=4pt]l9.south east) node[ann, midway, xshift=8pt] {removed by the exact backends};
    \draw[decorate, decoration={brace, amplitude=4pt}, thick] ([xshift=78pt]l8.north east) -- ([xshift=78pt]l9.south east) node[ann, midway, xshift=8pt] {removed by the shot-based simulator};
  \end{tikzpicture}
  \caption{Sources of error entering the quantum CFD solution, ordered from the physical model down to the quantum hardware, with the quantity that measures each level at right. Levels 1--3 are common to any LBM solver and are outside the scope of this paper. Levels 4--6 are measured by the metrics of Sec.~\ref{sec:code_verification} and levels 7--9 by the coefficient-vector error of Eq.~(\ref{eq:eX}): $e_s$ on the shot-based backend measures level 7, and $e_q$ on the quantum processor measures levels 7--9 together; the noisy simulator gives $e_n$, its prediction of levels 7--9 together. Errors at levels 4--9 are committed at every time step and accumulate through the time marching; the accumulated error $e_T$ is measured against the classical LBM solution. The exact backends remove levels 7 to 9 except for the synthesis error of the general loading circuit (Sec.~\ref{sec:statevector}).}
  \label{fig:error_levels}
\end{figure}

A CFD engineer asks two things of a solver's output: how far is it from the true solution, and how reproducible is it? For a quantum CFD solver, the answer must be assembled from errors made at nine levels, from the physical model down to the hardware. Figure~\ref{fig:error_levels} arranges them as a stack in three tiers: the classical model (levels 1 to 3), the quantum algorithm (levels 4 to 7), and the quantum hardware (levels 8 and 9). The quantum-algorithm levels can be evaluated on classical backends for small $N$. The first three levels are those of any LBM solver: the continuum assumption, the kinetic model with its $\mathcal{O}(\mathrm{Ma}^{2})$ compressibility error and BGK collision operator, and the truncation of the lattice in space and time. They are outside the scope of this paper. The BGK and halfway bounce-back choices are well validated~\cite{kruger_lattice_2016}. Because VQCFD is formulated from the classical LBM, we take the classical LBM solution as the reference against which level 4 and the levels below it are judged, as in formal verification practice~\cite{william_l_oberkampf_verification_2010, roache_quantification_1997}. This section describes how levels 4 to 9 are measured. Section~\ref{sec:results} reports the findings for levels 4 to 7. For levels 8 and 9 it gives a noisy simulation and preliminary hardware observations; the full treatment is in Ref.~\cite{carter_copen_benchmarking_2027}.

The budget is an accounting framework, not an additive decomposition of the error into nine separately measured parts. Apart from the synthesis error of the general loading circuit, this paper isolates levels 4, 5, and 7 and measures levels 8 and 9 jointly with level 7. Two principles govern the bookkeeping. First, every quantity returned by the quantum processor is delivered as a pair, a point estimate and an interval. The point values feed the solver arithmetic, and the intervals propagate alongside them through the same linear maps. Later steps are nonlinear: the normalization of the coefficients, the velocity as a ratio, and the time marching. These are therefore intervals on the circuit estimates, not confidence intervals on the flow solution. The solver's numbers are thus never blurred by the uncertainty. The results of Sec.~\ref{sec:results} report point values and, for the sampled runs, the spread over four independent runs; the intervals themselves are not reported in this paper. Second, levels 4 to 9 are committed afresh at every time step and propagate through the solution, so per-step accuracy must be judged against the accumulated error at the target time, as for any explicit time-marching scheme~\cite{kruger_lattice_2016}. The four backends of Sec.~\ref{sec:platform} let the levels be switched on one at a time (Fig.~\ref{fig:error_levels}). Circuit emulation and state-vector simulation evaluate every observable exactly and so remove levels 7 to 9, isolating the algorithm's own errors. (There is one exception, a synthesis approximation in the general loading circuit that persists on an exact backend; it is described in Sec.~\ref{sec:statevector}.) The shot-based simulator adds level 7 and nothing else. The noisy simulator and the QPU add levels 8 and 9. The results reported in this paper were obtained with \vqcfdS{}, for which level 6 is absent.

The budget is consistent with the principle that Rivero and Wack state for application-level research on quantum hardware: in the presence of errors, the result of a quantum computation is to be interpreted as the output of an experiment~\cite{pedro_rivero_quantum_2026}. From the conventions of the experimental sciences they distill five practices; Table~\ref{tab:practices} lists each with its counterpart here.

\begin{table}[hbt!]
  \centering
  \caption{IBM's best practices for application-level research~\cite{pedro_rivero_quantum_2026} and their counterparts in the error budget}
  \label{tab:practices}
  \small
  \begin{tabular}{>{\raggedright\arraybackslash}p{0.19\textwidth} >{\raggedright\arraybackslash}p{0.37\textwidth} >{\raggedright\arraybackslash}p{0.36\textwidth}}
    \toprule
    Practice & What it requires & Counterpart in this work \\
    \midrule
    Reproducibility & Reporting where, when, and what was executed & Device, number of qubits, transpiler setting, shots, and dated calibration of every run \\[2pt]
    Validity of inference & Establishing that an output carries signal and is not noise; separating variance-limited from bias-limited results & Levels 7--9 and the acceptance threshold \\[2pt]
    Calibrated confidence & Uncertainty propagated through the full workflow, mitigation and post-processing included & An interval attached to every estimate by the platform; here, point values and the spread over four runs, which is not a confidence interval \\[2pt]
    Independent corroboration & Exact references on tractable instances; symmetries or conservation laws beyond them & The state-vector reference and the mass-conservation check \\[2pt]
    Resource accountability & Quantum and classical costs reported separately and compared at matched accuracy & Circuit counts, shots, QPU-active time, and classical wall-clock time \\
    \bottomrule
  \end{tabular}
\end{table}

Levels 4 to 6 are measured by the metrics of Sec.~\ref{sec:code_verification}. Levels 7 to 9 are measured by two further quantities, defined here and used in Sec.~\ref{sec:results}. When the per-step error $e_b$ and the cumulative error $e_T$, both defined in Sec.~\ref{sec:code_verification}, are evaluated on a sampled or noisy backend, as in Sec.~\ref{sec:shotbased}, they include the errors of those levels as well as the representation error. The output of a time step before decoding is the coefficient vector $\boldsymbol{a}$ that the circuits deliver, $M$ coefficients per lattice velocity (36 numbers for the Couette case of Sec.~\ref{sec:results}). From it the flow state, and in particular the velocity field $\boldsymbol{u}$, is decoded classically (for small $N$).
For each velocity, the normalized coefficients and their norm are the $c_v$ and $\Lambda_v$ of Fig.~\ref{fig:Algorithm}. The reference for levels 7 to 9 is the exact state-vector result, $\boldsymbol{a}_{\mathrm{sv}}$ and $\boldsymbol{u}_{\mathrm{sv}}$, and not the classical LBM solution. It carries levels 4 and 5 and, for the general loading circuit, a synthesis error of about $10^{-6}$ (Sec.~\ref{sec:statevector}) that is negligible beside the errors measured against it. For a backend $X$, the coefficient-vector error and the velocity-profile error are
\begin{equation}
\label{eq:eX}
 e_X = \frac{\|\boldsymbol{a}_X - \boldsymbol{a}_{\mathrm{sv}}\|}{\|\boldsymbol{a}_{\mathrm{sv}}\|}, \qquad
 e_X^{u} = \frac{\|\boldsymbol{u}_X - \boldsymbol{u}_{\mathrm{sv}}\|}{\|\boldsymbol{u}_{\mathrm{sv}}\|},
\end{equation}
in the Euclidean norm. The backend $X$ is $s$ for the shot-based simulator, which measures level 7 alone; $n$ for the noisy simulator, which measures levels 7 to 9 as the published calibration predicts them; and $q$ for the quantum processor, which measures levels 7 to 9 as realized. The acceptance threshold is placed on $e_q$ for a hardware run and on $e_n$ for a noisy simulation. At the current stage of code development it is placed on the coefficient vector rather than on the velocity profile because the profile is far more sensitive. The threshold is a provisional development milestone, not a criterion for a usable flow solution. The coefficient-vector error measures what the circuits deliver; the velocity-profile error shows what that means for the flow.

\subsection{Reformulation, Representation, and Optimization (Levels 4 to 6)}
\label{sec:code_verification}

The platform embeds the measurement of these three levels in the solver, exploiting the fact that, for small $N$, classical LBM solutions can be computed alongside VQCFD results and the VQCFD equations can be solved algebraically. The LBM equation, Eq.~(\ref{eq:lbm}), advances the distribution function from $f_v(t)$ to $f_v(t+\Delta t)$, which we write as $f_v(t+\Delta t) = \mathcal{F}(f_v(t))$. The classical LBM solver within the platform provides this reference at every time step. The VQCFD formulation rearranges the same equations into $f_v^{Q}(t+\Delta t) = \mathcal{F}^{Q}(f_v(t))$.

Level 4, reformulation, accounts for the approximations introduced when a classical CFD model is converted into variational quantum form. In converting the LBM update, VQCFD replaces the density by a constant reference density ($\rho_0 = 1$ in the runs of this paper) in the term of the equilibrium distribution that is quadratic in the velocity. The density varies freely in all other terms. Large spatial variations in density could make $\mathcal{F}^{Q}$ deviate from $\mathcal{F}$.
The level is measured by solving $\mathcal{F}^{Q}$ algebraically, with the same cost-function routine and the same reference density as the quantum solver, and reporting the relative error
\begin{equation}
\label{eq:cv_4}
 e_{av} = \frac{\sqrt{\sum_j^{N} \left[ f_{vj}^Q({t+\Delta t}) - f_{vj}({t+\Delta t}) \right]^2}}{\sqrt{\sum_j^{N} \left[ f_{vj}({t+\Delta t}) \right]^2}}.
\end{equation}
The same metric serves code verification. For a case in which the density is uniform and equal to $\rho_0$ the approximation is exact, so $e_a$ must reach machine precision for a correct formulation and implementation, and any larger value indicates an error in the derived formulas or in their implementation. Applied in this way, $e_a$ exposed two errors in the derived formula during development, both since corrected.

Level 5, the representation error, arises because $N$ field values are represented by $M \ll N$ numbers, as in a truncated basis or a reduced-order model. In \vqcfdS{} each distribution function is held as $M$ cosine modes (Sec.~\ref{sec:vqa}), so the representation error is the truncation error of that basis. It is small for smooth fields and grows for fields with sharp structure. Amplitude encoding stores a normalized vector; the physical scale and sign are carried classically. The level is measured by the per-step relative error of the represented field against the reference,
\begin{equation}
\label{eq:cv_11}
 e_{bv} = \frac{\sqrt{\sum_j^{N} \left[ f^{(M)}_{vj}({t+\Delta t}) - f_{vj}({t+\Delta t}) \right]^2}}{\sqrt{\sum_j^{N} \left[ f_{vj}({t+\Delta t}) \right]^2}},
\end{equation}
where $f^{(M)}_{v}$ is the field reconstructed from the $M$ retained modes. It is evaluated on an exact backend, where it measures level 5 alone when the state preparation is exact (Sec.~\ref{sec:statevector}). The reference is the classical LBM update advanced one step from the solver's current state. Hence $e_b$ is a local, per-step error even on a sampled or noisy backend, and the accumulated error is measured by $e_T$, defined below.
 The encoding is also checked before the first step: the initial condition decoded from the prepared state is compared with its target in the relative $L_2$ norm, for the density and for each velocity component.

Level 6, the convergence of a classical optimizer, arises only in \vqcfdP{}~\cite{syamlal_computational_2024-1}. There, substituting the PQC representation into the update gives the nonlinear equation $f(\boldsymbol\theta_v(t+\Delta t)) = \mathcal{F}^{Q}(f_v(t))$, which an optimizer solves for the circuit parameters $\boldsymbol\theta_v$. The cost landscape is non-convex, and barren plateaus (Sec.~\ref{sec:approaches}) and local minima can stall the optimizer~\cite{mcclean_barren_2018, larocca_barren_2025, wang_noise-induced_2021}. At the $i$-th iteration the trial parameters $\boldsymbol\theta_v^i$ give, up to additive constants, the cost $\mathcal{C}(\boldsymbol\theta_v^i) = f(\boldsymbol\theta_v^i)^2 - 2\,\mathcal{F}^{Q}(f_v(t))\,f(\boldsymbol\theta_v^i)$, whose minimum lies at the solution. Because the reference is known classically for small $N$, the true minimum $\mathcal{C}_{\mathrm{true}} = f_v(t+\Delta t)^2 - 2\,\mathcal{F}^{Q}(f_v(t))\,f_v(t+\Delta t)$ is also known, and the level is measured by the deviation
\begin{equation}
\label{eq:cv_10}
 e_{cv} = \frac{\mathcal{C}_{\mathrm{true}} - \mathcal{C} \left( \boldsymbol\theta_v^i \right)}{\mathcal{C}_{\mathrm{true}}},
\end{equation}
tracked over the iterations. The measure applies when the reformulation is exact, so that the classical solution minimizes the cost. \vqcfdS{} computes the coefficients in closed form, with no iteration, so level 6 is absent from every result in this paper. We keep it in the budget so that the budget applies to variational solvers in general.

The cross-cutting measure is the accumulated error at the end of the simulation. For cases that reach a steady state, or for which an analytic transient is available, the final field is compared with the reference obtained from the classical LBM solver within the platform,
\begin{equation}
\label{eq:cv_12}
 e_{Tv} = \frac{\sqrt{\sum_j^{N} \left[ f^{(M)}_{vj}({t_f}) - f_{vj}({t_f}) \right]^2}}{\sqrt{\sum_j^{N} \left[ f_{vj}({t_f}) \right]^2}},
\end{equation}
where the capital subscript marks it as the cumulative error over all time steps rather than the error of one level.
The metrics $e_a$, $e_b$, and $e_T$, with $e_c$ for \vqcfdP{}, form the verification pipeline of Sec.~\ref{sec:platform}. On an exact backend they establish the correctness of the formulation and implementation and quantify the algorithm's own error. On the shot-based, noisy, and hardware backends the same $e_b$ and $e_T$ are reported with the additional levels switched on.

\subsection{Estimation (Level 7)}
\label{sec:estimation}

Every multi-product (Fig.~\ref{fig:Algorithm}) the quantum processor returns is a mean over $n_s$ repeated executions of a circuit. In VQCFD each such quantity is an overlap amplitude $w$ estimated from the probability $p = w^{2}$ of one outcome, the all-zeros bitstring on the measured register, of one assembled circuit. The processor runs the circuit $n_s$ times and reports the number of successes $Z$. Everything else happens on the classical side, which treats $Z$ as a draw from a binomial distribution with unknown $p$. Three consequences follow. First, the uncertainty of an estimate scales as $1/\sqrt{n_s}$, so halving the error costs four times the shots~\cite{knill_optimal_2007}. Second, the error in the estimated probability is random and zero-mean, although quantities decoded from it through nonlinear steps can carry a small bias. Third, the error is fully characterized by $n_s$. As a result, level 7 is isolated by $e_s$ on a noiseless shot-based simulator and, for a single measurement, by the interval width against $n_s$.

The solver needs a statement of uncertainty with every estimate, so the platform attaches to each one an exact binomial (Clopper--Pearson) confidence interval. Its coverage, the probability that the interval contains the true value, holds for every finite $n_s$, without a normal approximation. The interval is transformed monotonically to an interval on $w$, which inherits the same guarantee. Because the square root is concave, the naive estimate $\sqrt{Z/n_s}$ systematically underestimates $w$. The known first-order bias is added back, provided the success count is at least 10, so that the correction is less noisy than the bias it removes. Acceptance of an estimate for any purpose always rests on its interval, never on the point value.

In the platform's full sampling protocol, a small pilot batch gauges magnitudes and sets the shot allocation. A fresh production batch of predetermined size then certifies the result, so that looking at the data never inflates the stated failure rate. One time step involves many intervals. A global failure budget $\delta_{\mathrm{total}}$ is therefore fixed in advance, and every estimate draws its share from it, so that the joint statement about the assembled update holds at confidence $1-\delta_{\mathrm{total}}$. The runs of Sec.~\ref{sec:results} do not exercise this allocation: they use a fixed $10^{4}$ or $10^{5}$ shots per circuit. The intervals were computed and logged at every step as a diagnostic, and the reported point values are bias-corrected. Finally, a probability carries no sign, so each signed quantity is recovered from two non-negative measurements, one of which is a reference shared by all retained modes. The resulting correlation between modes is carried explicitly as a covariance matrix, not treated as independent noise. As a result, the uncertainty bookkeeping is the same on every backend. That is what allows a result on hardware to be compared with the same result on a simulator on equal terms.

\subsection{Compilation and Execution (Levels 8 and 9)}
\label{sec:hardware_noise}

Compilation is unitarily exact up to synthesis tolerance. But decomposing a circuit into the device's native gates, and routing its qubits across limited connectivity, inserts SWAP gates, which exchange the states of two qubits, and lengthens the circuit. That increases its exposure to every error at the execution level (level 9)~\cite{zhu_quantum_2025}. Hence level 8 is measured by the compiled single- and two-qubit native gate counts $G_1$ and $G_2$, the measurement count $G_m$, and the depth $D_c$. The platform reports these per circuit class after transpilation, the compilation just described, against a named device and calibration. From these counts and the device's calibration data, it estimates the clean fraction before a job is submitted: the probability that a shot executes with no fault anywhere in the circuit,
\begin{equation}
\label{eq:psucc}
P_{\mathrm{succ}} = P_{\mathrm{post}}\,(1-\varepsilon_1)^{G_1}\,(1-\varepsilon_2)^{G_2}\,(1-\varepsilon_m)^{G_m}\,e^{-D_c/\lambda},
\qquad
\lambda = \frac{T_{\min}}{\tau_g},\quad \frac{1}{T_{\min}} = \frac{1}{T_1}+\frac{1}{T_2},
\end{equation}
where $\varepsilon_1$, $\varepsilon_2$, and $\varepsilon_m$ are the single-qubit, two-qubit, and readout error rates, $\tau_g$ the gate duration, $T_1$ and $T_2$ the relaxation and dephasing times, and $P_{\mathrm{post}}$ the post-selection success probability: the fraction of shots kept when a result is accepted only if the circuit's auxiliary (ancilla) qubits are measured in a prescribed state. It equals one for the general loading circuit, which uses no ancilla qubits, and so for the circuits reported here. The logarithmic construction post-selects on ancilla qubits, with a probability that depends on the coefficients and has not been measured.
 A circuit class is called \emph{Feasible} if $P_{\mathrm{succ}} \ge 0.8$, \emph{Borderline} if $P_{\mathrm{succ}} \ge 0.4$, and \emph{Infeasible} otherwise, or if its qubit count exceeds the device's. The clean fraction is a calibration-based estimate that treats the error sources as independent; it is not a measured probability of a correct result. The classes describe a circuit's exposure before mitigation, so even a Feasible circuit may need its bias corrected to meet the acceptance threshold below. The same statistics give an estimate of the QPU-active time of a run, a lower bound on wall-clock time that excludes queueing and submission latency.

Level 9 behaves differently from level 7: shot noise is variance, hardware noise is bias. In the simplest useful model, the faulty shots return uniformly random bitstrings. The measured expectation value is then, to leading order, the ideal one scaled by the clean fraction, $\langle O\rangle_{\mathrm{meas}} = P_{\mathrm{succ}}\langle O\rangle$. (For the probability of a single bitstring on $m$ measured qubits, there is also a uniform floor of $(1-P_{\mathrm{succ}})/2^{m}$.) Like a discretization or modeling error, this bias does not average away. Real devices also fluctuate and drift, which this simple model leaves out. More shots make the answer converge more tightly to the wrong value, and the shot term stops mattering beyond roughly $(1-P_{\mathrm{succ}})^{-2}$ shots, about 25 at $P_{\mathrm{succ}} = 0.8$ for an observable of unit scale. Level 9 is measured, together with levels 7 and 8, by $e_n$ and $e_q$ of Eq.~(\ref{eq:eX}). The mitigation planned follows from the bias--variance split; none of it is applied in this paper. Readout error can be mitigated by inverting a measured noise matrix~\cite{bravyi_mitigating_2021}. Coherent gate errors can be converted into incoherent ones by randomized compiling, which averages a circuit over randomly chosen equivalent versions of itself~\cite{wallman_noise_2016}. Published error rates omit crosstalk and drift over hours, so the clean fraction is to be measured on the day of the run, with circuits whose answers are known, and divided out. This would turn the residual hardware uncertainty into a variance-like term that is quoted with the result~\cite{cai_quantum_2023}. The diagnostic circuits that accompany the solver's own circuits in every block submitted to a device, the uncertainty model, and the shot budget that follows from it are described with the hardware results in Ref.~\cite{carter_copen_benchmarking_2027}.

Two further checks close the loop with the CFD. First, the acceptance test is pre-specified: for the results of Sec.~\ref{sec:results}, a run passes while its coefficient error is at most 0.10 ($e_q$ on hardware, $e_n$ on the noisy simulator). Second, CFD offers checks that generic quantum algorithms lack: discrete mass conservation and the residual of the discrete governing equations. Neither needs the exact solution. In this work they are evaluated classically after the run, from the field reconstructed on the lattice from the returned coefficients. That is practical at the lattice sizes studied here; its cost grows with $N$. The Compendium regards verifiability as a necessary condition for real-world usefulness~\cite{kammerlander_compendium_2026}; extending these checks to lattices too large to reconstruct is part of the work ahead.

\section{Results: Plane Couette Flow}
\label{sec:results}

The test case for everything that follows is plane Couette flow: fluid between two parallel no-slip walls, with the upper wall moving at constant speed and the lower wall fixed, started from rest. It is chosen for three reasons. First, it has an analytic Navier--Stokes solution, including the start-up transient, and the classical LBM reproduces the analytical steady solution exactly~\cite{kruger_lattice_2016}, so the reference used for levels 4 to 9 is itself on firm ground. Second, its advection term vanishes identically, so the case isolates what the present formulation must get right first: diffusion, the BGK collision including the quadratic terms of the equilibrium distribution, the wall boundary conditions, and the amplitude encoding. Nonlinear advection is left to the Taylor--Green and lid-driven cavity cases, and pressure-driven flow to the Poiseuille case (Sec.~\ref{sec:status}). Third, at $4\times4$ lattice points it is small enough for the same circuits to be run on classical simulators and on quantum processors.

Table~\ref{tab:couette_case} lists the case. The flow is laminar ($\mathrm{Re} = 1.33$) and well inside the low-Mach limit of the lattice Boltzmann model ($\mathrm{Ma} = 0.050$). The relaxation time, $\tau/\Delta t = 0.761$ in lattice units, lies in the band that keeps numerical dissipation low~\cite{kruger_lattice_2016}. All runs use \vqcfdS{} with $M = 4$ retained cosine modes, one streamwise and four cross-channel ($M_x \times M_y = 1\times4$), on a register of $n = 4$ qubits. The state-vector and shot-based runs (Secs.~\ref{sec:statevector} and \ref{sec:shotbased}) advance the full 100 time steps. The noisy simulation (Sec.~\ref{sec:noisysim}) advances nine steps. The hardware runs (Sec.~\ref{sec:hardware_runs}) execute the circuits of a single time step of the same case. Their purpose is to measure how sampling and device noise carry into the flow solution, not to produce the solution.

A step needs, for each velocity, the products of the cosine modes with each distribution function and with each pair of distribution functions, in the bulk and at each wall the velocity reflects from. Before any reduction this is $(M+1)\,[N_v(N_v+3)/2]\,(N_v+N_w)$ circuits, where $N_w$ is the number of wall reflections: 4{,}050 for this case. Three reductions bring it to $455M$. The uniform mode is read from the reference circuit ($M+1$ becomes $M$); pairs that enter the equilibrium with zero weight are not measured; and velocities that reflect from the same wall share its circuits. A step at $M = 4$ therefore has 1{,}820 distinct circuits, on a $4\times4$, $8\times8$, or $16\times16$ lattice. The widths, gate counts, depths, and QPU times that follow are for the general loading circuit (Sec.~\ref{sec:vqa}). Each family of multi-products (Sec.~\ref{sec:vqa}) is measured with four circuits: a reference circuit, which carries the uniform mode, and one offset circuit for each of the three non-uniform modes, from which the sign of that mode's contribution is recovered (Sec.~\ref{sec:estimation}). Each circuit acts on the $n$ index qubits, one mask qubit, up to four work qubits for the mask, and, when it carries a non-uniform mode, one selector qubit and one qubit per direction in which the mode varies: $n+1$ to $n+7$ qubits here, which is 5 to 11 qubits on the $4\times4$ lattice. The qubits beyond the $n$ index qubits are auxiliary: they serve to apply the mask and the cosine mode and hold no flow data. Transpiled at optimization level 1 (the transpiler's levels run from 0, no optimization, to 3, the most effort) to the 16-qubit IBM Heron r3 layout of Sec.~\ref{sec:noisysim}, the circuits carry on average 34, 49, 53, and 56 two-qubit gates for $M = 1$, 2, 3, and 4. Their compiled depth is at most 225 for $M = 1$ and 348 for $M \ge 2$. The noisy simulation of Sec.~\ref{sec:noisysim} transpiles at optimization level 3 and decomposes circuits to a different depth before transpiling, so its circuits differ from those counted here.

At $10^{5}$ shots per circuit, a step of this case draws $1.8\times10^{8}$ shots. The platform estimates the QPU-active time of such a step on the 16-qubit Heron r3 layout of Sec.~\ref{sec:noisysim}, at its published calibration of 2026-10-23. The estimate is $4.3\times10^{3}$~s (1.2~h), with each shot lasting 24~$\mu$s on average. It rises to $6.2\times10^{3}$~s (1.7~h) when each circuit class is charged $1/P_{\mathrm{succ}}$ times its shots (Eq.~(\ref{eq:psucc})). This second figure is a noise-adjusted cost estimate, not a procedure: faulty shots cannot be identified and discarded. Of the 1{,}820 circuits, 566 are Feasible and 1{,}254 Borderline. Both figures are lower bounds on wall-clock time. They exclude queueing and submission latency and assume a 1~$\mu$s reset between shots; with the processor's default delay of 250~$\mu$s between shots, the same step would take about 14~h. The estimate scales with the shot count. At the 5{,}000 shots per circuit of the hardware runs (Sec.~\ref{sec:hardware_runs}), it agrees with the QPU time those runs used: with the 250~$\mu$s delay it gives 41.5~min, against about 42~min measured on \texttt{ibm\_pittsburgh}. On an IBM Nighthawk r2 processor, whose default delay is 1~$\mu$s, the same step took about 2.5~min, against 3.6~min from the estimate, which uses the gate and readout times of the Heron r3.

For this $4\times4$ case the logarithmic construction is the more expensive of the two. A step has the same 1{,}820 circuits, but they are 8 to 17 qubits wide instead of 5 to 11 and carry on average 550 two-qubit gates instead of 56 after transpilation at the same settings. Circuits wider than the 16-qubit layout (up to 17 qubits at $4\times4$ and 21 at $16\times16$) were transpiled without routing, so their two-qubit counts are lower bounds. This applies to 576 of the 1{,}820 circuits at $4\times4$ and to 1{,}548 at $16\times16$; the routed circuits alone average 627 and 1{,}057 two-qubit gates. None of the general-loading circuits is affected. The logarithmic construction remains the more expensive on a $16\times16$ lattice, with 814 two-qubit gates on average against 322. Its gate count grows with $\log_2 N$ while that of the general loading circuit grows with $N_d$, so it becomes the cheaper one only on larger lattices; we have not measured where. This is why the sampled, noisy, and hardware runs of this paper use the general loading circuit.

\begin{table}[hbt!]
  \centering
  \caption{The plane Couette test case}
  \label{tab:couette_case}
  \small
  \begin{tabular}{ll}
    \toprule
    Lattice & D2Q9, $4\times4\times1$ cells, $\Delta x = 50~\mu$m, domain $0.2\times0.2\times0.05$~mm \\
    Walls & moving wall at $+y$ ($U = 0.1$~m/s), fixed wall at $-y$, both no-slip (halfway bounce-back) \\
    Fluid & $\nu = 1.5\times10^{-5}$~m$^2$/s; $\mathrm{Re} = 1.33$, $\mathrm{Ma} = 0.050$, $\tau/\Delta t = 0.761$ \\
    Time stepping & $\Delta t = 1.45\times10^{-5}$~s, $N_t = 100$ steps from rest \\
    Solver & \vqcfdS{}; cosine (DCT-II) basis, modes $M_x/M_y/M_z = 1/4/1$ ($M = 4$), $n = 4$ register qubits \\
    State preparation & general loading circuit (sampled, noisy, and hardware runs); \\
     & logarithmic construction (exact verification) \\
    Reference & classical LBM solver within the platform, run alongside at every step \\
    \bottomrule
  \end{tabular}
\end{table}

\subsection{State-Vector Simulation}
\label{sec:statevector}

With exact arithmetic, the method reproduces the classical LBM solution to round-off over 100 steps. The state-vector backend evaluates every multi-product exactly. The state it acts on is exact when prepared by the logarithmic construction. The general loading circuit, as synthesized by Qiskit, omits components of the profile smaller than about $10^{-5}$ of the field, which leaves an error of about $10^{-6}$ in the first steps of the transient. Unless noted otherwise, the values in this subsection are for the general loading circuit, the preparation of the sampled, noisy, and hardware runs. The sampling, compilation, and execution levels (7 to 9) are switched off, and the run measures the algorithm's own errors, at the reformulation and representation levels (4 and 5), over the full 100 steps. The optimization level (6) is absent in \vqcfdS{}. The run executed 182{,}000 circuits over the 900 advancements (100 steps $\times$ 9 velocities), between 148 and 328 primitive circuits per advancement. The widest circuit had 11 qubits, and the deepest an as-executed depth of 90. We ran all three solvers on the same machine, an AWS c7a.4xlarge instance (AMD EPYC 9R14, 16 vCPUs, 32~GB of memory). The state-vector run with the general loading circuit took 487~s on a single CPU thread. With the logarithmic construction it took 7{,}070~s (71~s per step) on the same machine and one thread, 14.5 times longer; its widest circuit had 17 qubits and its deepest a depth of 671. The circuit-emulation backend took 7.9~s (7.87--7.91~s over three runs), also on a single thread, and the classical LBM solver 0.46~s (0.454--0.457~s over three runs) on three MPI ranks. The classical solver thus used three processes and the others one thread, so the times are not like for like. All times are solver wall-clock, excluding start-up and post-processing. These timings measure the cost of simulating the quantum circuits classically, not the cost of the algorithm on a quantum processor. At a lattice this small, no quantum method is expected to be faster than classical LBM.

With the logarithmic construction the state-vector and circuit-emulation runs agree to $1.3\times10^{-13}$ or better in the coefficient vector at every step. With the general loading circuit they differ by $5.6\times10^{-7}$ at step 100 (at most $1.5\times10^{-6}$ over the run), which is the Qiskit synthesis error described above. The encoded initial condition reproduced its target to a relative $L_2$ error of $1.2\times10^{-16}$ in the velocity components and exactly in density. 
Sign recovery met its precondition, that the encoded distribution functions be non-negative, in all 183{,}300 recoveries (three per family of multi-products per step, one for each non-uniform mode), checked by requiring each recovered value to be no larger in magnitude than its reference. Circuits and sign recoveries are counted separately. Each family uses four circuits, one reference and three offsets, and a step has 611 families, of which 156 reuse circuits already run. The 182{,}000 circuits are 455 distinct families $\times$ 4 circuits $\times$ 100 steps, and the 183{,}300 recoveries are 611 families $\times$ 3 modes $\times$ 100 steps.

We measured level 4, the reformulation, at every time step and every velocity direction: the maximum of $e_a$ over the run was $1.8\times10^{-16}$, at step 21 and $v = 5$, i.e., machine precision. For this case the density is uniform and equal to the reference density, so the reference-density approximation is exact and this value constitutes the code verification of Sec.~\ref{sec:code_verification}, including the wall treatment: the derived VQCFD update and its implementation reproduce the classical LBM update exactly.

Level 5 is the representation error of the retained modes. With four cells across the channel the four cross-channel modes are a complete basis, so this case verifies the implementation and does not test truncation, and the representation error is at round-off: $e_b$ is at most $3.0\times10^{-15}$ with the logarithmic construction. In that run $e_a$ is at most $2.1\times10^{-16}$, the streamwise velocity differs from the classical LBM solution by $1.3\times10^{-13}$ at step 100 (at most $1.6\times10^{-13}$ over the run), the mass changes by $1.3\times10^{-13}$ over the 100 steps, and none of the 183{,}300 sign recoveries violates its precondition.

\begin{figure}[hbt!]
    \centering
    \includegraphics[width=0.6\textwidth]{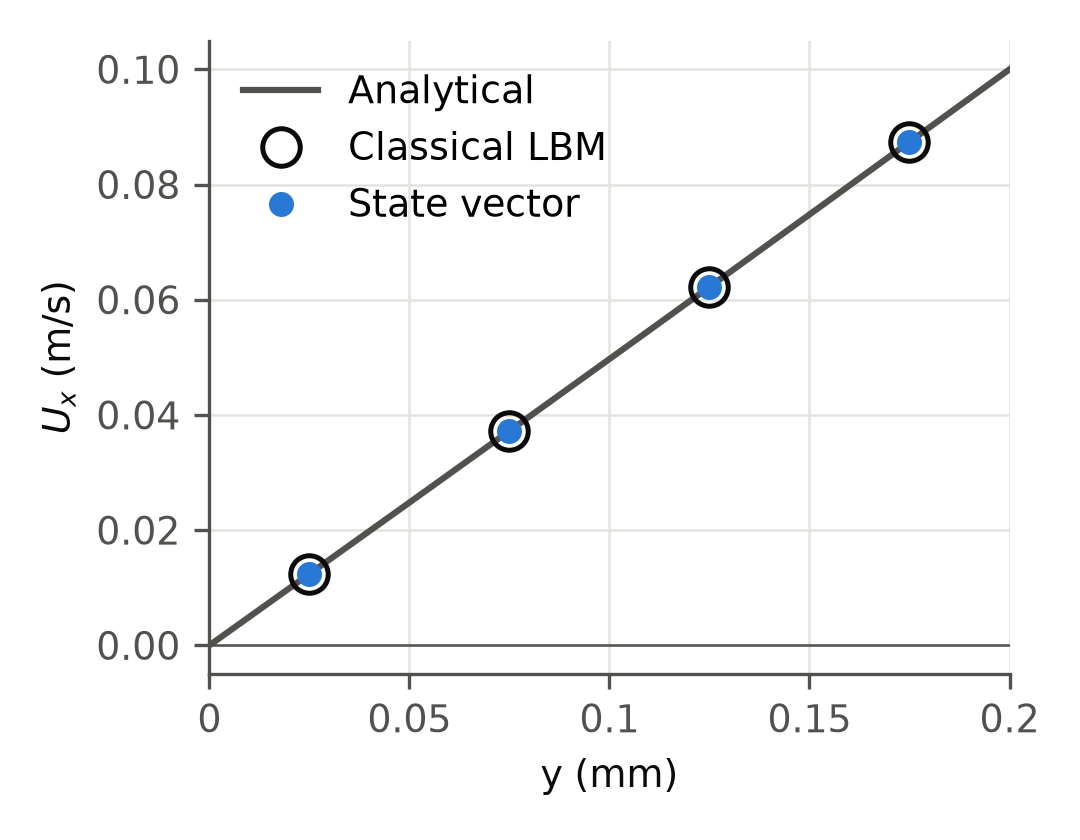}
    \caption{Streamwise velocity across the channel at step 100: state-vector run, classical LBM, and the analytical Couette solution. The state-vector run shown used the general loading circuit; the circuit-emulation profile coincides with it to $2\times10^{-6}$ and is not shown.}
    \label{fig:couette_profile}
\end{figure}

We also built a classical solver that applies the same projected update directly to the $M$ coefficients of each distribution function. Over 100 time steps its coefficient vector agrees with that of the state-vector run with the logarithmic construction to better than $10^{-12}$ at every step, a difference at the level of accumulated round-off. Its cost per step does not depend on $N$: it is the same on a $4\times4$ lattice as on a $2^{23}\times2^{23}$ lattice, and it has no setup step whose cost depends on $N$. Table~\ref{tab:statevector_errors} gives $e_b$ per velocity direction for the general loading circuit, together with the cumulative error $e_T$ at the final step. Its values of about $10^{-6}$ come from the synthesis of that circuit, an error of the compilation level (level 8) that appears even on an exact simulator. They are three orders of magnitude below the sampling error of Sec.~\ref{sec:shotbased} and do not affect the comparisons that follow. For the general loading circuit
 the per-step error is below $4\times10^{-6}$ for every population, with root-mean-square values between $2\times10^{-7}$ and $8\times10^{-7}$, and it stays at that level: at the final step $e_T$ lies between $1.5\times10^{-7}$ and $1.8\times10^{-6}$. In flow units the streamwise velocity at step 100 differs from the classical LBM solution by $2.0\times10^{-6}$ (relative $L_2$ over the 16 cells, and at most $8.3\times10^{-6}$ over the run; Fig.~\ref{fig:couette_profile}), mass is conserved to $5\times10^{-10}$, and no population is negative. This is the configuration against which the sampled, noisy, and hardware runs are compared: with the same circuits the exact backend gives a per-step error of about $10^{-6}$, so any error above it is attributable to sampling, compilation to a device, and execution (levels 7 to 9).

\begin{table}[hbt!]
  \centering
  \caption{State-vector run with the general loading circuit: error $e_b$ per time step (extrema of absolute values and root-mean-square over the 100 steps) and cumulative error $e_T$ at the final step, by velocity direction $v$ of the D2Q9 lattice}
  \label{tab:statevector_errors}
  \small
  \begin{tabular}{crrrr}
    \toprule
    $v$ & $e_b$ max & $e_b$ min & $e_b$ RMS & $e_T$ \\
    \midrule
    0 & $8.8\times10^{-7}$ & $4.4\times10^{-16}$ & $2.0\times10^{-7}$ & $1.7\times10^{-7}$ \\
    1 & $1.3\times10^{-6}$ & $4.9\times10^{-16}$ & $2.5\times10^{-7}$ & $1.5\times10^{-7}$ \\
    2 & $1.3\times10^{-6}$ & $5.1\times10^{-16}$ & $2.5\times10^{-7}$ & $2.5\times10^{-7}$ \\
    3 & $1.2\times10^{-6}$ & $4.7\times10^{-16}$ & $2.7\times10^{-7}$ & $1.7\times10^{-6}$ \\
    4 & $2.1\times10^{-6}$ & $4.4\times10^{-16}$ & $4.5\times10^{-7}$ & $1.5\times10^{-6}$ \\
    5 & $2.3\times10^{-6}$ & $8.9\times10^{-16}$ & $4.1\times10^{-7}$ & $1.8\times10^{-6}$ \\
    6 & $3.8\times10^{-6}$ & $3.5\times10^{-16}$ & $8.3\times10^{-7}$ & $1.7\times10^{-6}$ \\
    7 & $3.6\times10^{-6}$ & $3.3\times10^{-16}$ & $8.0\times10^{-7}$ & $1.4\times10^{-6}$ \\
    8 & $2.3\times10^{-6}$ & $8.7\times10^{-16}$ & $3.4\times10^{-7}$ & $1.6\times10^{-6}$ \\
    \bottomrule
  \end{tabular}
\end{table}

\subsection{Shot-Based Simulation}
\label{sec:shotbased}

Sampling error is modest in a single step but accumulates over the trajectory. The shot-based stage replaces each exact multi-product with its estimate from a finite number of measurements on a noiseless simulator, so it isolates level 7, sampling. We ran the full 100-step trajectory at $10^{4}$ and at $10^{5}$ shots per circuit. Each run marches from its own previous state, so sampling error made at one step is carried into the next. Each shot count was run four times with independent sampling. Table~\ref{tab:shots} gives the errors in the form of Table~\ref{tab:statevector_errors}: the per-step error $e_b$ of each velocity direction, which here includes sampling, for the first run, and the cumulative error $e_T$ against classical LBM at the final step as the minimum, median, and maximum over the four runs.

\begin{table}[hbt!]
  \centering
  \caption{Shot-based runs over 100 steps at $10^{4}$ and $10^{5}$ shots per circuit, by velocity direction $v$: per-step error $e_b$ of the first run (extrema of absolute values and root-mean-square over the 100 steps), and cumulative error $e_T$ at the final step as minimum / median / maximum over four independently sampled runs}
  \label{tab:shots}
  \footnotesize
  \setlength{\tabcolsep}{4pt}
  \begin{tabular}{c rrrc rrrc}
    \toprule
    & \multicolumn{4}{c}{$10^{4}$ shots} & \multicolumn{4}{c}{$10^{5}$ shots} \\
    \cmidrule(lr){2-5} \cmidrule(lr){6-9}
    $v$ & $e_b$ max & $e_b$ min & $e_b$ RMS & $e_T$ (four runs) & $e_b$ max & $e_b$ min & $e_b$ RMS & $e_T$ (four runs) \\
    \midrule
    0 & 0.018 & 0.0020 & 0.0084 & 0.011 / 0.026 / 0.032 & 0.0051 & 0.0007 & 0.0026 & 0.0032 / 0.0053 / 0.012 \\
    1 & 0.041 & 0.0031 & 0.017 & 0.015 / 0.032 / 0.039 & 0.011 & 0.0006 & 0.0053 & 0.0065 / 0.0097 / 0.014 \\
    2 & 0.038 & 0.0046 & 0.017 & 0.014 / 0.027 / 0.042 & 0.0094 & 0.0009 & 0.0052 & 0.0075 / 0.012 / 0.014 \\
    3 & 0.058 & 0.0017 & 0.029 & 0.088 / 0.13 / 0.25 & 0.022 & 0.0016 & 0.0097 & 0.021 / 0.029 / 0.059 \\
    4 & 0.054 & 0.0086 & 0.031 & 0.094 / 0.17 / 0.21 & 0.019 & 0.0019 & 0.0095 & 0.019 / 0.029 / 0.056 \\
    5 & 0.094 & 0.0084 & 0.041 & 0.13 / 0.16 / 0.23 & 0.028 & 0.0004 & 0.013 & 0.018 / 0.029 / 0.052 \\
    6 & 0.10 & 0.010 & 0.044 & 0.11 / 0.20 / 0.26 & 0.027 & 0.0022 & 0.015 & 0.026 / 0.033 / 0.072 \\
    7 & 0.076 & 0.0087 & 0.040 & 0.083 / 0.12 / 0.21 & 0.030 & 0.0015 & 0.013 & 0.018 / 0.034 / 0.046 \\
    8 & 0.085 & 0.0062 & 0.043 & 0.086 / 0.14 / 0.26 & 0.038 & 0.0023 & 0.015 & 0.012 / 0.021 / 0.065 \\
    \bottomrule
  \end{tabular}
\end{table}

We find that sampling raises the per-step error from about $10^{-6}$ with the same circuits on the exact backend to between $10^{-3}$ and $10^{-1}$ (RMS values of 0.003 to 0.044). Its RMS falls by a factor of 2.9--3.3 from $10^{4}$ to $10^{5}$ shots, close to the $\sqrt{10} = 3.16$ expected of sampling error (Sec.~\ref{sec:estimation}), and it is largest for the diagonal directions $v = 5$--8, which carry the smallest populations. Unlike the representation error of the state-vector run, it accumulates: at step 100 the median $e_T$ over the four runs is 0.026--0.20 at $10^{4}$ shots and 0.005--0.034 at $10^{5}$ shots, larger than the RMS per-step error in every direction. The directions $v = 0$--2 accumulate several times less error than $v = 3$--8 in every run.

\begin{figure}[hbt!]
    \centering
    \includegraphics[width=0.9\textwidth]{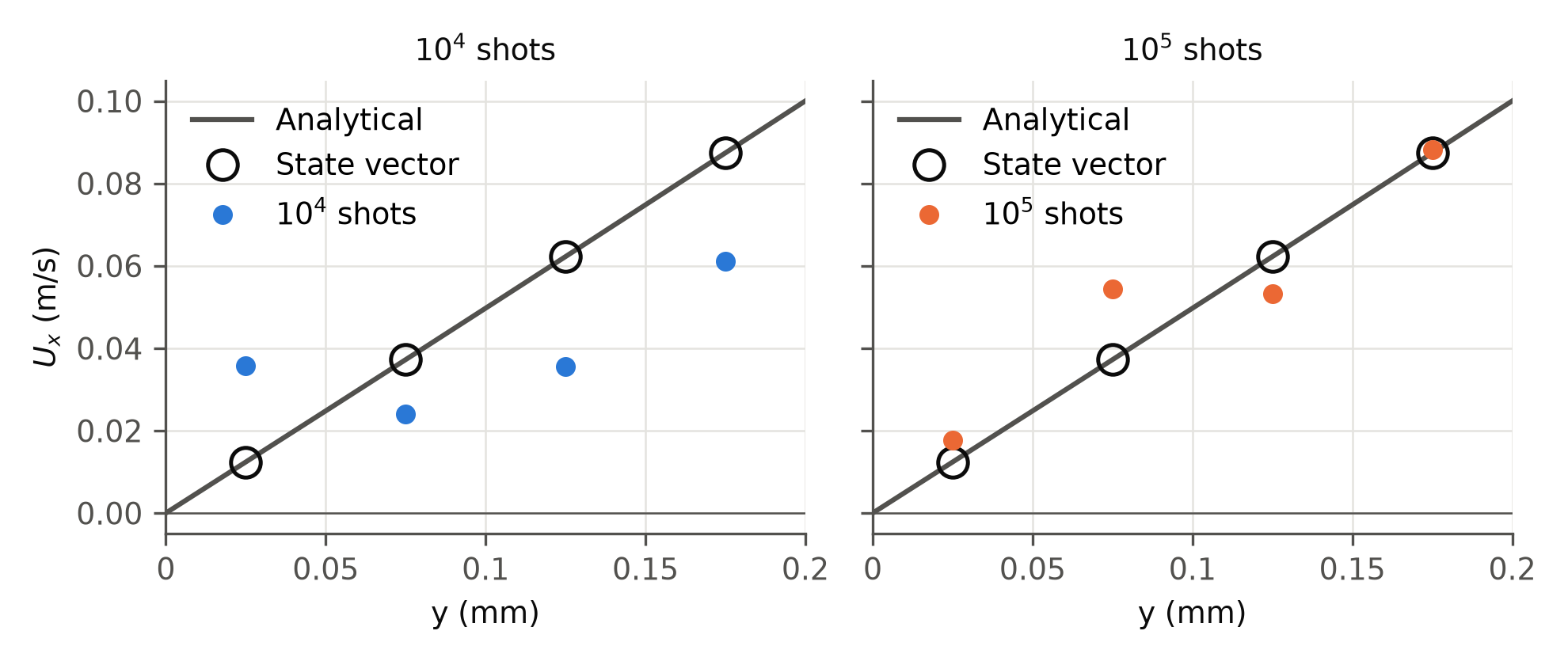}
    \caption{Streamwise velocity across the channel at step 100, shot-based runs at $10^{4}$ (left) and $10^{5}$ (right) shots per circuit, with the state-vector run and the analytical Couette solution; the first of four runs at each shot count, which has the largest velocity error of its four.}
    \label{fig:couette_shots}
\end{figure}

In flow units, the streamwise velocity at step 100 differs from the classical LBM solution by 14--40\% over the four runs at $10^{4}$ shots (median 23\%) and by 9.1--18\% at $10^{5}$ shots (median 10\%), in the relative $L_2$ norm over the 16 cells. Figure~\ref{fig:couette_shots} shows the first run at each shot count, which has the largest velocity error of its four. At $10^{4}$ shots the profile is no longer monotone across the channel, and at $10^{5}$ shots it stays close to the analytical profile except in the two interior cells, which have leveled out. Ten times more shots reduces, but does not remove, the build-up of sampling error: the median velocity error falls by a factor of about two, while the median of $e_T$ falls by about 2 to 7 across directions (Table~\ref{tab:shots}); the velocity-error ranges overlap, and from step 8 to step 90 the $10^{5}$-shot runs keep the velocity error between 2.5\% and 22\%. Neither of the runs shown produces a negative population. The largest mass drift over a run is 0.6--2.4\% at $10^{4}$ shots and 0.3--0.8\% at $10^{5}$ shots, with no consistent sign.

\subsection{Noisy Simulation}
\label{sec:noisysim}

Under a simulated device noise model, the solution exceeds the acceptance threshold at its fifth step, so the run fails the test from that step on. The noisy stage adds levels 8 and 9, compilation to a named device and execution under its noise model, to sampling. Each circuit is transpiled at optimization level 3 to IBM Heron r3 (\texttt{ibm\_pittsburgh}, at its published calibration of 2026-10-23, the day of the hardware run on that processor). It is then simulated with Qiskit Aer under the device's noise model: depolarizing gate errors, thermal relaxation over each gate, and readout error, with nothing fitted. The device is restricted to the 16 physical qubits used on hardware and the 15 CZ couplers among them, so circuits are laid out and routed as on the hardware. Over those qubits the median single-qubit (SX) error is $\varepsilon_1 = 2.0\times10^{-4}$, the median CZ error $\varepsilon_2 = 1.6\times10^{-3}$, the median readout error $\varepsilon_m = 2.9\times10^{-3}$, and the median $T_1$ and $T_2$ are 286 and 305~$\mu$s (device-wide medians: $2.2\times10^{-4}$, $1.6\times10^{-3}$, $4.5\times10^{-3}$, 257 and 269~$\mu$s). Every run uses $10^{5}$ shots per circuit, the budget of the $10^{5}$-shot trajectory of Sec.~\ref{sec:shotbased}, so the difference between the two runs is the effect of device noise.

We applied no error mitigation. In this closed flow the total mass is known in advance and could be restored by rescaling each step. But that would correct only a loss common to all circuits, and it is not available where no such invariant is known beforehand. Error mitigation in general is future work (Sec.~\ref{sec:status}). The trajectory is a single realization. Twelve independent repeats of one noisy step, from the exact state at step 7, give a single-step $e_n$ between 0.050 and 0.057 and a median mass loss of 1.8\% (2.1\% at most). The spread due to sampling is small beside the bias, and the per-step mass loss of the trajectory, 1.7--2.0\%, agrees with that of the repeats.

We marched the noisy trajectory from the initial condition for nine steps and stopped it there because of its run time, about 3.5~h, and not because of the behavior of the solution.
 Table~\ref{tab:noisy} gives its errors against the exact state-vector trajectory. The coefficient error $e_n$ grows at every step and exceeds the 0.10 acceptance threshold at step 5. Each step loses about 1.8\% of the mass, so by step 6 the solution has lost more than 10\% of it, and from step 4 on the density is below 1 in every cell. The density already departs from 1 at the first step, where it ranges from 0.949 to 1.035 (Table~\ref{tab:noisy}). The trajectory therefore leaves the constant-density regime in which the reformulation is exact from its first step, so the noisy solution may also carry an error from holding $\rho_0 = 1$ (level 4); we have not separated it (Sec.~\ref{sec:discussion}). Over the same steps the $10^{5}$-shot trajectory without device noise keeps $e_s \le 0.011$ and its mass within 0.1\%, so the loss of mass is the effect of device noise. No population goes negative within the nine steps.

\begin{figure}[hbt!]
    \centering
    \includegraphics[width=0.6\textwidth]{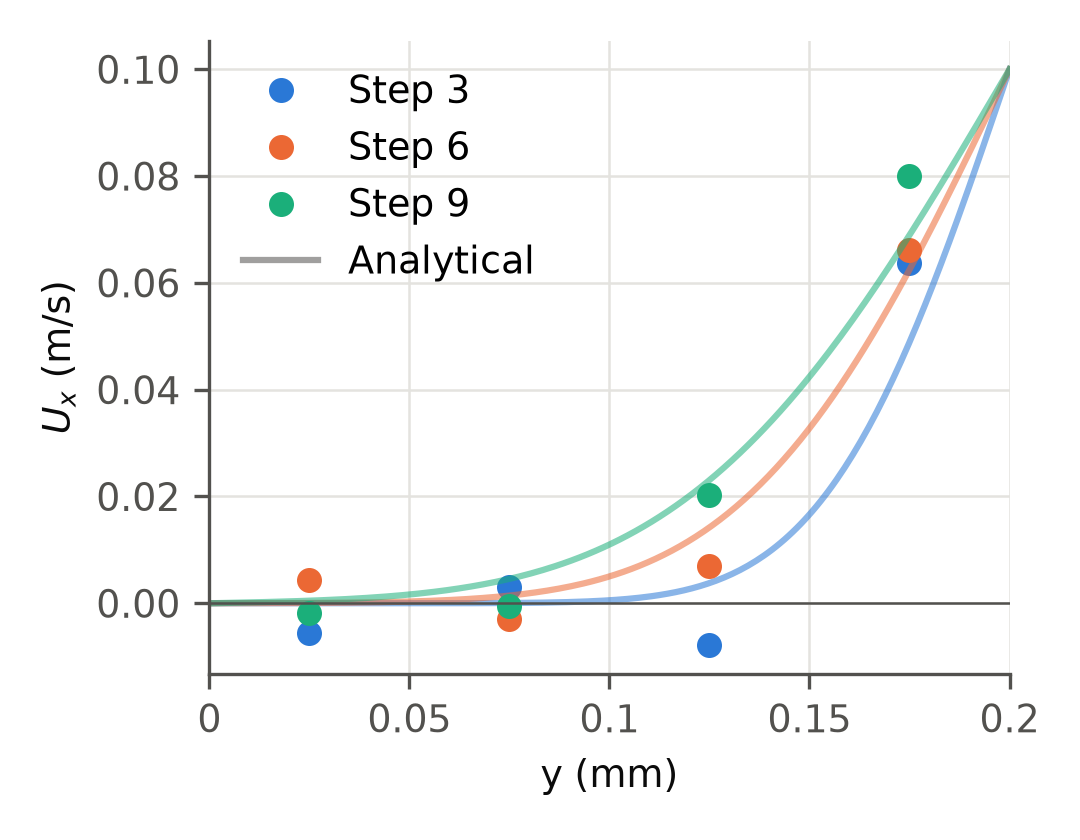}
    \caption{Streamwise velocity across the channel at steps 3, 6, and 9 of the noisy trajectory on the Heron noise model, $10^{5}$ shots per circuit, with the analytical Couette solution at the same times.}
    \label{fig:couette_noisy}
\end{figure}

In flow units, the velocity error does not follow the coefficient error. Over steps 1--6 the velocity error of the noisy run, 9--46\%, is of the same size as that of the noise-free $10^{5}$-shot trajectory, 9--24\%; only from step 7 is it clearly larger, 16--26\% against 5--10\%. The 46\% at step 1 is a relative error of a profile that is still close to zero. This reflects how the velocity is assembled, not robustness to noise. The velocity is a ratio of populations, $u = \sum_v C_{xv} f_v/\rho$, so an error that the noise makes equally in opposite lattice directions cancels in it. Under the noise model it does: in the repeated step, opposite directions are damped nearly equally and the errors in their profiles largely coincide. That relies on the noise being fixed, so that the circuits of opposite directions see nearly the same noise. On hardware the circuits run at different times on a device whose noise drifts, so the cancellation cannot be relied on and is not a form of error mitigation. The acceptance test therefore stays on $e_n$, a norm over all coefficients, which no cancellation can reduce. Figure~\ref{fig:couette_noisy} shows the velocity profile at steps 3, 6, and 9: the cell next to the moving wall follows the analytical solution, while the three cells farther from it scatter about it, some with small negative velocities.

\begin{table}[hbt!]
  \centering
  \caption{Noisy trajectory on the Heron noise model, $10^{5}$ shots per circuit: errors of Eq.~(\ref{eq:eX}) against the exact state-vector trajectory, mass, and density, with the errors of the noise-free $10^{5}$-shot trajectory ($e_s$, $e_s^{u}$) over the same steps. Values of $e_n$ above the 0.10 acceptance threshold are in bold, as are mass losses above 10\%, which are marked for reference and are not part of the acceptance test; the rule after step 4 marks the last step within both}
  \label{tab:noisy}
  \small
  \begin{tabular}{ccccccc}
    \toprule
    Step & $e_n$ & $e_n^{u}$ & Mass ratio & Density range & $e_s$ & $e_s^{u}$ \\
    \midrule
    1 & 0.042 & 46\% & 0.983 & 0.949--1.035 & 0.0044 & 24\% \\
    2 & 0.080 & 17\% & 0.965 & 0.915--1.039 & 0.0057 & 18\% \\
    3 & 0.096 & 20\% & 0.946 & 0.904--1.005 & 0.0081 & 19\% \\
    4 & 0.098 & 21\% & 0.928 & 0.898--0.976 & 0.0077 & 20\% \\
    \midrule
    5 & \textbf{0.107} & 9\%  & 0.911 & 0.886--0.949 & 0.0090 & 12\% \\
    6 & \textbf{0.117} & 17\% & \textbf{0.894} & 0.872--0.928 & 0.0093 & 9\% \\
    7 & \textbf{0.129} & 26\% & \textbf{0.878} & 0.854--0.916 & 0.0071 & 10\% \\
    8 & \textbf{0.146} & 26\% & \textbf{0.861} & 0.829--0.904 & 0.0076 & 5\% \\
    9 & \textbf{0.163} & 16\% & \textbf{0.845} & 0.812--0.885 & 0.0107 & 5\% \\
    \bottomrule
  \end{tabular}
\end{table}

\subsection{Quantum Hardware Runs}
\label{sec:hardware_runs}

One time step of the Couette case, step 7 to step 8, has been run on quantum processors of three vendors: Rigetti Cepheus-1-108Q and IQM Garnet (the latter with a 60-circuit subset), through Amazon Braket, and IBM Heron r3 and Nighthawk r2 processors; runs on trapped-ion processors are in progress. Each run is taken through the same stages as the simulations above: sampling alone, the noisy simulator built from the device's published calibration, and the processor itself. It is compared with the exact state-vector step, circuit by circuit and as an assembled step, in the two measures of Eq.~(\ref{eq:eX}). The hardware runs use the general loading circuit. The campaign is continuing, and its numbers are expected to change as error mitigation is applied; the quantitative results, with the diagnostic experiments behind them, will be reported in Ref.~\cite{carter_copen_benchmarking_2027}.

The three preliminary observations that follow will be documented in Ref.~\cite{carter_copen_benchmarking_2027} (in preparation); no data are shown here, and they should be read as indications only. They are consistent with Sec.~\ref{sec:hardware_noise}. The hardware error behaves as a bias, a systematic loss of signal, and not as noise that more shots would average away. A device's published calibration under-predicts it, so a run must carry its own calibration circuits. And because the solver combines circuits by difference, a correction that is right for each circuit alone may make the assembled step worse. A better step can be relied on only when it holds by construction, through better circuits or a better way of combining them, and not when it may depend on errors that happen to cancel.

\section{What the Results Show}
\label{sec:discussion}

This section draws conclusions from the Couette results of Sec.~\ref{sec:results}. They hold for this case. Section~\ref{sec:advantage} considers how far they may extend.

Table~\ref{tab:glance} collects the results. The three simulation stages answer, one error level at a time, the two questions with which Sec.~\ref{sec:errors} began: how far the solution is from the true one, and how reproducible it is. At the reformulation level (level 4), we find the error at machine precision: the reformulation reproduces the classical LBM update at every step. At the representation level (level 5), the four retained modes are a complete basis for this case, and with an exact state preparation the representation error is at round-off (at most $3.0\times10^{-15}$). The general loading circuit used for the sampled runs adds a Qiskit synthesis error of about $10^{-6}$, a level 8 error that persists even on an exact backend. At the sampling level (level 7), the error of a single step is modest, with RMS values of 0.003 to 0.04, and it falls with the square root of the shot count. But it is carried from each step into the next. After 100 steps the velocity profile is in error by a median of 23\% at $10^{4}$ shots and 10\% at $10^{5}$. At the compilation and execution levels (levels 8 and 9), the error is a bias. Under the published calibration of an IBM Heron processor, the simulated trajectory loses 1.8\% of its mass at every step and exceeds the acceptance threshold at its fifth step.

\begin{table}[hbt!]
  \centering
  \caption{Results for the Couette case at a glance}
  \label{tab:glance}
  \small
  \begin{tabular}{p{0.24\textwidth} p{0.27\textwidth} p{0.40\textwidth}}
    \toprule
    Level & Measure and backend & Value \\
    \midrule
    4, reformulation & $e_a$, state-vector & at most $2.1\times10^{-16}$ \\[2pt]
    5, representation & $e_b$, state-vector & at most $3.0\times10^{-15}$ with the logarithmic construction \\[2pt]
    8, state-preparation synthesis & $e_b$, state-vector & about $10^{-6}$ with the general loading circuit \\[2pt]
    7, sampling, one step & RMS of $e_b$, shot-based & 0.008--0.044 at $10^{4}$ shots; 0.003--0.015 at $10^{5}$ \\[2pt]
    7, sampling, 100 steps & velocity error, shot-based & median 23\% (14--40\%) at $10^{4}$ shots; 10\% (9.1--18\%) at $10^{5}$ \\[2pt]
    7--9, device noise & $e_n$, noisy simulator, $10^{5}$ shots & 0.042 at step 1; above 0.10 from step 5; 0.163 at step 9 \\[2pt]
    7--9, device noise & mass, noisy simulator & about 1.8\% lost per step \\
    \bottomrule
  \end{tabular}
\end{table}

Five conclusions follow.

\paragraph{The formulation and its implementation are verified for this case.} \vqcfdS{} reproduces the classical LBM update exactly. The reformulation is exact along the constant-density reference trajectory, so on that trajectory the errors measured at the other levels come from sampling and the device, not from the method. Sampling and device noise perturb the distributions away from that trajectory, however, and can thereby activate errors associated with the reference-density approximation. The present study does not separately quantify this interaction.

\paragraph{Sampling error accumulates.} A per-step error that falls as one over the square root of the shots is not enough, because the error of one step becomes part of the state for the next. In these ensembles of four runs, ten times the shots reduced the median velocity error after 100 steps by only about a factor of two, and the ranges overlapped. Four runs at two shot counts cannot establish how the accumulated error scales with the shot count.

\paragraph{Device noise is a bias, not a scatter.} More shots do not reduce it. The two error sources therefore need different remedies: more shots or better estimators for sampling, and error mitigation for the device (Sec.~\ref{sec:hardware_noise}). This conclusion rests on the noisy simulation; actual hardware errors may also include fluctuations and drift that the noise model does not represent. The logged intervals cover the ideal values in the $10^{5}$-shot run but not in the noisy run, as expected when noise adds a bias that shot-noise intervals do not capture. The preliminary hardware observations, reported separately (Sec.~\ref{sec:hardware_runs}), are consistent with it.

\paragraph{A per-step acceptance test is necessary but not sufficient.} A simulation needs an error that does not accumulate over the trajectory, and neither sampling error nor device noise yet has that property. More precisely, the solver must control the propagation of these errors so that the accumulated error in the quantities of interest stays within an application-defined tolerance over the required simulation horizon. The cumulative error $e_T$ and the conservation checks of Sec.~\ref{sec:hardware_noise}, which need no exact solution, are the measures by which progress should be judged.

\paragraph{The QPU time of a step can be predicted, and accuracy bought with shots is slow.} The platform estimates QPU time from transpiled circuit statistics and the device calibration. Its estimate agreed closely with the time used on an IBM Heron processor, 41.5~min against about 42~min measured on \texttt{ibm\_pittsburgh} at 5{,}000 shots per circuit, and overestimated the time on a Nighthawk processor, 3.6~min against about 2.5~min. At $10^{5}$ shots per circuit, a single step of this $4\times4$ case needs at least 1.2~h of estimated QPU-active time. Separately, in noiseless shot-based simulation, 100 steps at that shot count still left a median velocity error of 10\%. No trajectory has been run on hardware.

The first four conclusions concern errors that arise whenever a solver estimates quantities from samples at every time step and carries them forward. They are not specific to the cosine basis. Hence we expect them to hold for other hybrid solvers that work this way, although this study tests only one.

Because \vqcfdS{} is a Galerkin projection, a classical solver in the same $M$ modes carries out the same update without sampling noise, at a cost per step that does not grow with $N$. Section~\ref{sec:statevector} confirms this for the Couette case. \vqcfdS{} therefore has, for this case, a cheap classical counterpart, and we use it as a testbed for the issues that hybrid solvers face rather than as a route to advantage. An advantage would need a representation with no such counterpart~\cite{cecile_quantum_2026}. Whether such a representation exists, and how the cost of the classical counterpart compares with that of the quantum path for other flows, in particular those with complex geometries, are part of the work ahead.

The case also leaves several things untested. With four cells across the channel, the four cross-channel modes are a complete basis, so truncation is not tested. The logarithmic construction, on which the scaling with $N$ rests, was run only on the exact backend: it has not been run with sampling or device noise, and its post-selection probability is unmeasured. The flow has no advection and constant density, so neither the decisive test of the scaling hypothesis (Sec.~\ref{sec:design_objectives}) nor the reference-density approximation of Sec.~\ref{sec:direct_encoding} is exercised. A $4\times4$ lattice is far below any size at which a quantum method could compete (Sec.~\ref{sec:advantage}). And the hardware results are preliminary (Sec.~\ref{sec:hardware_runs}). The next tests are listed in Sec.~\ref{sec:status}.

\section{Prospects for Quantum Advantage: A Perspective}
\label{sec:advantage}

This section is a perspective. No quantum advantage is shown or claimed in this paper, and a $4\times4$ Couette flow cannot settle whether VQCFD could one day outrun classical CFD. An advantage would need three things, none yet established: a mode count $M$ that stays small as the lattice and the Reynolds number grow; no classical method that exploits the same small $M$ at similar cost; and a favorable end-to-end cost, including readout. For the Couette case the second condition is not met, because a cheap classical counterpart exists (Sec.~\ref{sec:discussion}). The same Galerkin argument applies to other flows; how the cost of the classical solver compares with that of the quantum path for those flows, in particular those with complex geometries, is open and has not been tested. In the rest of this section, we set the measurements of Secs.~\ref{sec:results} and \ref{sec:discussion} beside published cost analyses and draw inferences, keeping clear which statements derive from our measurements and which rest on cited work.

\subsection{What Quantum Advantage Means}
\label{sec:advantage_terms}

A quantum computer can hold a flow field far more compactly than a classical computer can. As an example, Choi and Moin estimate that wall-resolved LES of the flow over a flat-plate airfoil of aspect ratio 4, at a chord Reynolds number of $10^{9}$, needs $N = 4.34 \times 10^{13}$ grid points~\cite{choi_grid-point_2012}. That count assumes a mesh stretched in the wall-normal direction. A uniform lattice cannot exploit the stretching and needs more points, a penalty we omit here. Storing a D3Q27 distribution set in double precision at every point ($27 \times 8$ bytes per point) would take about 9.4~petabytes. That is roughly the memory anticipated for an entire exascale system~\cite{slotnick_cfd_2014}. In amplitude encoding, each distribution function on this lattice needs only $n = \log_2 N \approx 46$ logical qubits.

Holding a field, however, is not the same as computing with it. Cecile et al.~\cite{cecile_quantum_2026} draw a distinction that frames this section. A \emph{representation} advantage, a field of $N$ values held in $\mathcal{O}(\log N)$ qubits, is common to every quantum CFD formulation, including ours. An \emph{end-to-end} advantage requires more. The complete workflow, from state preparation through measurement and post-processing, must deliver a prescribed accuracy faster than an optimized classical method that exploits the same problem structure, including the classical tensor-network solvers discussed in Sec.~\ref{sec:design_objectives}. A compact encoding by itself does not imply a speedup.

We also use a few terms from the Compendium of Super-Quadratic Computational Quantum Advantages~\cite{kammerlander_compendium_2026}. An \emph{asymptotic speedup} describes how the quantum and classical costs grow with problem size. A \emph{finite-size advantage} means that a quantum implementation is faster on a particular problem. Neither implies the other. Constant factors, input and output costs, error correction, and compilation decide where, or whether, a \emph{crossover} occurs: the problem size beyond which the quantum method becomes the faster of the two~\cite{kammerlander_compendium_2026, hoefler_disentangling_2023}. Finally, an \emph{algorithm} carries a guarantee relating its output, accuracy, success probability, and cost, whereas a \emph{heuristic} performs well in practice without one. VQCFD, like every variational method, is a heuristic in this sense.

\subsection{Published Cost Estimates}
\label{sec:published_estimates}

Published estimates fall into two groups. Some count the resources a fault-tolerant quantum computer would need for a given flow. Others bound how large a speedup a method can achieve at all. They rest on very different assumptions, and Table~\ref{tab:estimates} summarizes them.

\begin{table}[hbt!]
  \centering
  \caption{Published cost estimates for quantum CFD}
  \label{tab:estimates}
  \small
  \begin{tabular}{>{\raggedright\arraybackslash}p{0.12\textwidth} >{\raggedright\arraybackslash}p{0.15\textwidth} >{\raggedright\arraybackslash}p{0.18\textwidth} >{\raggedright\arraybackslash}p{0.19\textwidth} >{\raggedright\arraybackslash}p{0.21\textwidth}}
    \toprule
    Study & Method & What is estimated & Result & Main caveat \\
    \midrule
    Zhuang et al.~\cite{zhuang_pathway_2025} & Fault-tolerant linear solver & Run time, two-dimensional grid of $2^{80}$ cells & 43 days, against about 130 years classically & Assumptions do not carry over to variational CFD~\cite{cecile_quantum_2026} \\[2pt]
    Penuel et al.~\cite{penuel_feasibility_2024} & Carleman LBM & Logical qubits $\times$ T gates, drag on a sphere & $10^{22}$--$10^{28}$ & Very weak upper bounds \\[2pt]
    Jennings et al.~\cite{jennings_end--end_2025} & Carleman LBM & Best possible speedup, three dimensions & At most $\mathrm{Re}^{9/8}$ (sub-quadratic), before readout & Truncation may need low $\mathrm{Re}$; T-gate factor about $10^{10}$ \\[2pt]
    Siegl et al.~\cite{siegl_efficient_2026} & Variational, tensor-based block encodings & Classical overhead & Up to $10^{3}$ below a tensor-network solver & Baseline is a tensor-network solver, not conventional CFD \\[2pt]
    Syamlal et al.~\cite{syamlal_computational_2024-1} (ours) & \vqcfdP{} & Time ratio $Q_{5E7}$ at $5\times10^{7}$ grid points & About $10^{12}$ (quantum slower) & Prototype against idealized classical code; accuracy not fixed \\
    \bottomrule
  \end{tabular}
\end{table}

\paragraph{Resource counts.} For fault-tolerant linear-solver methods, Zhuang et al.~\cite{zhuang_pathway_2025} estimate 43 days for a two-dimensional grid of $2^{80}$ cells, against an estimated 130 years classically. Cecile et al.\ caution that the assumptions behind this estimate do not carry over to variational CFD~\cite{cecile_quantum_2026}. For Carleman-linearized lattice Boltzmann, Penuel et al.~\cite{penuel_feasibility_2024} found products of logical (error-corrected) qubits and T gates, the gates that dominate the cost of a fault-tolerant computation, of $10^{22}$--$10^{28}$ for drag on a sphere, counts they describe as very weak upper bounds.

\paragraph{A bound on the speedup.} The most complete analysis, by Jennings et al.~\cite{jennings_end--end_2025}, shows that Carleman-linearized lattice Boltzmann can achieve at most a sub-quadratic speedup. In three dimensions the classical cost grows as $\mathrm{Re}^{3}$, and the quantum cost at best as $\mathrm{Re}^{1.875}$, a speedup of at most $\mathrm{Re}^{9/8}$. Quadratic speedups are not expected to yield an advantage on early fault-tolerant machines, because of the overheads of error correction~\cite{babbush_focus_2021, kammerlander_compendium_2026}. Jennings et al.\ account for four costs: convergence of the Carleman truncation, restrictions on the time step, scaling of the condition number, and extraction of data. The cap follows from the condition number, which they prove can be no better than $\mathcal{O}(\sqrt{N}\,N_t)$, where $N_t \sim \mathrm{Re}^{3/4}$ is the number of sequential time steps. Readout adds a further overhead $q_M$, which is $\mathcal{O}(\mathrm{Re}^{3/8})$ for the drag force when coherent amplitude estimation is used. The T-gate cost per query adds a constant factor of roughly $10^{8}$ in two dimensions and $10^{10}$ in three. Convergence of the truncation may also require a low $\mathrm{Re}$, whereas an advantage requires a high one.

\paragraph{Variational methods.} Siegl et al.~\cite{siegl_efficient_2026} treat the nonlinear advection term with tensor-based block encodings inside a variational time-stepping scheme. For turbulent Taylor--Green fields, they report a classical overhead up to three orders of magnitude below that of a fully classical tensor-network solver. Their baseline, however, is a tensor-network solver, not conventional CFD. Our own first estimate was made in the NSF SBIR Phase~I project~\cite{syamlal_computational_2024-1}. It found VQCFD about $10^{12}$ times slower than classical LBM at an industrial size. A roofline performance model of classical LBM on Frontier was compared with a performance model of VQCFD calibrated on circuits executed on IBM processors with up to 120 qubits. In that model, the parameter count, the optimizer iterations, and the circuit execution time were each assumed to scale with $n = \log_2 N$. We defined the metric $Q_{5E7} = T_{\mathrm{VQCFD}}/T_{\mathrm{classical}}$ at $5\times10^{7}$ grid points, a typical industrial size, so that $Q_{5E7} \le 1$ would signify an advantage, and obtained $Q_{5E7} \sim 10^{12}$. This is a finite-size measure and a rough upper bound: an unoptimized two-dimensional prototype was compared with an idealized classical implementation, and the estimate predates \vqcfdS{}. It also compares time to solution without fixing the accuracy of the result or costing the extraction of a quantity of interest. Cecile et al.\ adopt it as the current baseline for variational quantum CFD~\cite{cecile_quantum_2026}.

\subsection{Costs VQCFD Avoids and Costs That Remain}
\label{sec:four_costs}

Of the four costs that Jennings et al.\ account for, two do not arise in VQCFD and two remain (Table~\ref{tab:four_costs}).

\begin{table}[hbt!]
  \centering
  \caption{The four costs of Jennings et al.~\cite{jennings_end--end_2025}, for Carleman LBM and for VQCFD}
  \label{tab:four_costs}
  \small
  \begin{tabular}{>{\raggedright\arraybackslash}p{0.24\textwidth} >{\raggedright\arraybackslash}p{0.32\textwidth} >{\raggedright\arraybackslash}p{0.34\textwidth}}
    \toprule
    Cost & Carleman LBM & \vqcfdS{} \\
    \midrule
    Truncation of the nonlinearity & Converges only below a Reynolds-number threshold & Does not arise; replaced by the number of modes $M$ \\[2pt]
    Condition number & No better than $\mathcal{O}(\sqrt{N}\,N_t)$ & Does not arise; no linear system is solved \\[2pt]
    Number of time steps & $N_t \sim \mathrm{Re}^{3/4}$ & The same \\[2pt]
    Data extraction & $\mathcal{O}(1/\varepsilon)$ per quantity, by amplitude estimation & $\mathcal{O}(1/\varepsilon^{2})$ per quantity by sampling, at every time step \\
    \bottomrule
  \end{tabular}
\end{table}

\paragraph{The two that do not arise.} The Carleman truncation does not arise, because the nonlinear collision operator enters the cost function directly (Sec.~\ref{sec:direct_encoding}), with no truncation hierarchy. The condition number does not arise, because no linear system is solved~\cite{cecile_quantum_2026}. These are restrictions removed, not speedups gained. In place of the Carleman truncation, VQCFD needs enough cosine modes $M$ to represent the flow at resolution $N$ to tolerance $\varepsilon$. No bound on $M$ is known, and how it grows is the subject of Sec.~\ref{sec:design_objectives}. In place of the condition number, the cost of a step is set by the number of circuits and shots, and both grow with $M$ (Sec.~\ref{sec:vqa}). In \vqcfdS{} no optimizer is used, so there is no training cost. In \vqcfdP{}, training is a cost of its own: gradients of generic variational circuits vanish exponentially with qubit count, and the known remedies are largely the structures that also allow classical simulation~\cite{larocca_barren_2025}.

\paragraph{The two that remain.} The number of time steps is the same, $N_t \sim \mathrm{Re}^{3/4}$, because VQCFD advances the same lattice Boltzmann update. Any advantage must therefore come from the cost per step. Data extraction also applies in full. Readout in VQCFD is based on observables: quantities such as drag, mean profiles, spectra, and probability density functions are estimated to a tolerance $\varepsilon$. The full field is never read out, since that costs $\mathcal{O}(N)$ for any method. On present hardware, however, each quantity is estimated by sampling, which costs $\mathcal{O}(1/\varepsilon^{2})$ shots, whereas the coherent amplitude estimation assumed for $q_M$ costs $\mathcal{O}(1/\varepsilon)$. Sampling also enters at every time step, not only at the final readout, because the multi-products of each step are estimated from samples. This paper measures that cost directly. On the Couette case the sampling error accumulates over the time steps, and ten times the shots reduced the final velocity error by only about half in our runs (Sec.~\ref{sec:discussion}).

\subsection{The Scaling Hypothesis}
\label{sec:design_objectives}

The governing quantity is $M(N,\mathrm{Re},\varepsilon)$, the number of cosine modes needed to hold the observables of interest within $\varepsilon$. The number of circuits per step, their two-qubit gate counts, and the shot count all grow with $M$ (Sec.~\ref{sec:vqa}). Our working hypothesis is that $M = \mathrm{polylog}(N)$ at fixed $\varepsilon$. For resolved turbulent flows $N$ grows with $\mathrm{Re}$ (Eq.~(\ref{eq:length_scaling})), so the hypothesis is to be read along such a family of flows. This is the strongest form of the hypothesis, and it is falsified if the measured $M$ grows polynomially in $N$ or $\mathrm{Re}$. It is not the only form that could yield an advantage. What an advantage requires is that the complete quantum cost, at matched accuracy, grow more slowly than the classical cost by more than a quadratic factor (Sec.~\ref{sec:published_estimates}); a mode count that grows as a sufficiently small power of $N$ could also meet that requirement. If $M$ grows faster than that, any advantage over conventional CFD shrinks toward the Carleman bound or vanishes. A compact $M$ is in any case not sufficient. The end-to-end cost, including readout (Sec.~\ref{sec:four_costs}), must also be accounted for, and there must be no classical counterpart whose cost scales similarly with $M$.

The hypothesis is demanding for a cosine basis. A truncated cosine expansion is a linear approximation. It converges rapidly for smooth fields such as the Couette profile, but slowly for structures that advection carries across the domain, such as fronts and vortices. For advection-dominated problems, the best error attainable with any $m$-dimensional linear subspace decays slowly with $m$. This is why projection-based reduced-order models struggle on transport problems~\cite{lee_model_2020, ohlberger_reduced_2016}. The flows with active advection, the Taylor--Green vortex and the lid-driven cavity, are therefore the decisive test (Sec.~\ref{sec:status}).

Quantum-inspired solvers give a reference point. They encode the field in a matrix product state, a chain of small tensors whose size is set by the bond dimension $\chi$, with $\mathcal{O}(\chi^{2}\log N)$ parameters, and need far fewer parameters than $N$. For three-dimensional Taylor--Green flow, the count grows as $\mathrm{Re}^{1.42}\log\mathrm{Re}$, well below the $\mathrm{Re}^{9/4}$ growth of $N$~\cite{gourianov_quantum_2022}. For two-dimensional flows up to $\mathrm{Re} = 10^{7}$, the bond dimension needed for a given error saturates at high $\mathrm{Re}$~\cite{holscher_quantum-inspired_2025}. These results show that turbulent fields can be compressed, but in a nonlinear, low-rank format rather than a truncated linear basis. By themselves, they do not establish polylogarithmic growth.

A small $M$ is also not enough against quantum-inspired solvers, because compressibility is what a classical tensor network exploits too. One route by which VQCFD could have a lower end-to-end cost than quantum-inspired CFD is a class of flows whose amplitude-encoded state is reachable by a polynomial-depth circuit but is not representable by a classical tensor network of tractable bond dimension. The decisive comparison, however, is of the complete update, state preparation, and readout at matched accuracy. Published evidence bears on the first half of the tensor-network condition and leaves the second open. Shallow circuits have been shown to prepare a synthetic turbulent field on $1024^{3}$ grid points~\cite{meng_geometric_2026} and smooth functions~\cite{bohun_entanglement_2026}. But the entanglement decay that makes these states easy to prepare is also what makes them easy for a tensor network. Both results concern periodic boxes, not wall-bounded flow. Neither compares the circuit depth required with the bond dimension required on the same field across a range of Reynolds numbers, which is the measurement that would locate the gap.

\subsection{Where VQCFD Stands}
\label{sec:where_stands}

In the staged view of Babbush et al.~\cite{babbush_grand_2026}, a primitive with evidence of advantage (Stage~I) is followed by instance families on which the advantage holds on average (Stage~II). VQCFD has not yet completed Stage~I. For \vqcfdS{}, a small $M$ is necessary but not sufficient, because the solver has a classical counterpart whose cost per step does not grow with $N$ (Sec.~\ref{sec:discussion}). Stage~I would need, in addition, evidence that the second condition stated at the head of Sec.~\ref{sec:advantage} is met. Any eventual comparison with classical methods must meet the criteria under which a heuristic may fairly be compared~\cite{kammerlander_compendium_2026}. It must fix the accuracy at which the methods are compared, include the cost of extracting the quantity of interest, and be made against a tuned classical baseline and the best available quantum-inspired tensor-network solver. Accuracy is therefore the first thing to establish, and it is what this paper has measured (Secs.~\ref{sec:results} and \ref{sec:discussion}).

\section{Project Status and Work Ahead}
\label{sec:status}

This section separates the results reported above from the rest of the work in the project. It covers work that has been done but is not reported here, and work that remains.

\subsection{Work Completed in the Project}

When the project began, the foundation consisted of the variational LBM formulation and its cost function, a two-dimensional prototype solver, and component circuits executed on IBM and IonQ hardware. It also included a quantified performance gap, together with approaches for closing it~\cite{syamlal_computational_2024, syamlal_computational_2024-1}.

The project has since added the OpenFOAM-compatible I/O, the D3Q19 and D3Q27 solver components, and the verification pipeline. Plane Couette flow has been verified against its analytical solution. The project has also added shot-budget reduction and parallel CPU/GPU circuit simulation on AWS. The same Couette time step has been run on Rigetti and IBM processors with the full set of circuits, and on IQM with a 60-circuit subset (Sec.~\ref{sec:hardware_runs}). Runs on IonQ hardware are in progress.

\subsection{Work Ahead}

The first item of remaining work is end-to-end three-dimensional integration and verification. The second is to take the Taylor--Green vortex, the lid-driven cavity, and Poiseuille flow through the same stages as the Couette case, exact, sampled, noisy, and hardware execution, and to larger lattices, using the logarithmic construction and measuring its post-selection probability. This requires circuit support for fields that vary jointly in both directions (Sec.~\ref{sec:vqa}). The first two cases test advection. Poiseuille flow tests pressure-driven flow and its boundary conditions. Its density varies with the pressure, so it also tests the reference-density approximation of Sec.~\ref{sec:direct_encoding}. Further items are HPC integration, error mitigation, device-specific circuit optimization, and conservation and residual checks for lattices too large to reconstruct (Sec.~\ref{sec:hardware_noise}). The project will also deliver a validated end-to-end QPU workflow, a crossover resource estimate at $5\times10^{7}$ cells, and an application proof of concept.

The scaling study will test the hypothesis of Sec.~\ref{sec:design_objectives}. It will sweep $N$ and $\mathrm{Re}$, measure the smallest $M$ that holds the observables within $\varepsilon$, and use a matrix-product-state representation of the same fields as a control. We are also developing an end-to-end cost accounting for VQCFD of the kind Jennings et al.\ made for Carleman LBM, in which every term is either bounded analytically or measured and extrapolated. It will be the subject of a future paper.

How long would a time step of \vqcfdS{} take on a quantum processor of 2029, and how does that time grow with the lattice size? A CFD engineer will ask this next, and the answer has a definite structure. At a fixed mode count $M$, the number of circuits per step is independent of $N$, and their width grows as $\log_2 N$. Their two-qubit count depends on how the state is constructed, and both counts grow with $M$. The answer rests on $M(N,\mathrm{Re},\varepsilon)$, the quantity the scaling study is designed to measure. The platform already estimates the QPU-active time of a step from the transpiled statistics of every circuit class on a named device (Sec.~\ref{sec:results}). Projecting that time to larger $N$ and to 2029 hardware, with the assumptions each step requires, is deferred to a separate paper, once the scaling measurements are in hand.

We expect any advantage in CFD to come from applications in which the mode count grows slowly with $N$, ideally as $\mathrm{polylog}\,N$, the quantities of interest stay few as $N$ grows, and the representation has no classical counterpart of similar cost. A co-design program with industrial and government organizations, beginning in 2027, will identify and develop such applications. For each, it will define the observable-based readout (Sec.~\ref{sec:four_costs}), validation benchmarks, and an application-specific workflow.

\section{Conclusion}
\label{sec:conclusion}
This paper has described \vqcfdS{}, a hybrid quantum--classical form of the lattice Boltzmann method, and QubitFlux, the platform that hosts it. Each time step is split between the two computers. The quantum computer estimates multi-products of the encoded distribution functions with $M$ cosine modes. The classical computer forms the $M$ new coefficients of each distribution function in closed form, with no optimizer. The nonlinear collision operator enters directly, with no linearization. We introduced a nine-level error budget, from the physical model down to the hardware. It lets a CFD engineer attribute the error of a quantum solution level by level, with a pre-specified acceptance test and checks, such as mass conservation, that need no exact solution.

Applying the budget to plane Couette flow on a $4\times4$ lattice, we separated the errors by level. The reformulation reproduces classical LBM to machine precision, and the four retained modes, a complete basis for this case, represent the solution to round-off with an exact state preparation ($e_b$ at most $3.0\times10^{-15}$). The general loading circuit used for the sampled runs adds an error of about $10^{-6}$ from Qiskit synthesis. The logarithmic construction, on which the scaling with $N$ rests, was verified only on the exact backend. For this case \vqcfdS{} has a cheap classical counterpart, so the case is a testbed and not a route to advantage. We find that sampling error accumulates, leaving median velocity errors of 23\% and 10\% after 100 steps at $10^{4}$ and $10^{5}$ shots per circuit. Simulated device noise is a bias: under the published calibration of an IBM Heron processor, the simulated trajectory loses 1.8\% of its mass per step and exceeds the acceptance threshold at its fifth step. The platform's estimate of QPU time agreed closely with the time measured on an IBM Heron processor and overestimated that on a Nighthawk processor.

For a hybrid solver that samples at every time step, per-step accuracy is not the right target. The error must not accumulate, and the cumulative error and the conservation checks are the measures of progress. Sampling error and device noise need different remedies: more shots or better estimators for the first, error mitigation for the second. These conclusions hold for this case, and we expect them to hold for other hybrid solvers that sample at every step.

Set beside published cost analyses, the results show where the open questions lie. VQCFD avoids the Carleman truncation and the condition number, but not the number of time steps or the cost of readout. Sampling at every step, one of the costs that remain, is the one this paper measured. Whether an advantage is possible rests on conditions the Couette case does not test (Sec.~\ref{sec:advantage}), among them how the number of retained modes $M$ grows with $N$, the Reynolds number, and the tolerance, and whether a representation can be found that keeps $M$ small and has no cheap classical counterpart. These results do not demonstrate quantum advantage, and at this lattice size none is expected.

What these results leave open, and the work under way to answer it, are set out in Sec.~\ref{sec:status}.

\section*{Acknowledgments}
This material is based upon work supported by the \emph{U.S. National Science Foundation}
under award No. 2450661. Any opinions, findings, and conclusions or recommendations expressed in this material are those of the authors and do not necessarily reflect the views of the National Science Foundation.

This research used resources of the Oak Ridge Leadership Computing Facility at the Oak Ridge National Laboratory, which is supported by the Advanced Scientific Computing Research programs in the \emph{Office of Science of the U.S. Department of Energy} under Contract No. DE-AC05-00OR22725. 

The Rigetti and IQM hardware runs, through Amazon Braket, and the parallel CPU/GPU circuit simulations were supported by research credits from \emph{Amazon Web Services}. Access to IonQ hardware was provided by \emph{QLab, the National Quantum Laboratory at Maryland}.

The authors employed ChatGPT (OpenAI) and Claude (Anthropic) to help refine and edit the manuscript text.

\bibliography{references,extra}

\end{document}